\documentclass{article}
\usepackage{graphicx} % Required for inserting images

\usepackage{preamble} % 

\title{A new theory of projection for \\
Cylindrical Algebraic Decomposition}
\author{Lucas Michel$^1$, Christopher W. Brown$^2$ and Pierre Mathonet$^1$}
\date{%
    $^1$ University of Liège\\
    $^2$ United States Naval Academy\footnote{The views expressed in this paper are those of the authors and do not reflect the official policy or position of the U.S. Naval Academy, Department of the Navy, the Department of War, or the U.S. Government.}\\%
    }

\begin{document}

\maketitle
\begin{abstract}
    We develop a new theoretical framework for Cylindrical Algebraic Decomposition (CAD) based on the notion of restricted order, yielding stronger projection results than the order-based one pioneered by~S.~McCallum. These results provide a foundation for further improvements.
\end{abstract}
\tableofcontents

\clearpage
\section{Introduction}
Cylindrical Algebraic Decomposition (CAD) is a fundamental tool in
algorithmic approaches to solving problems involving sign constraints
on polynomials over the real numbers.  The problems most relevant to
the present work are the satisfiability of logical formulas that include polynomial
constraints as atoms, and quantifier elimination for formulas that
contain quantified variables, but there are other applications as
well, including determining the dimension of semi-algebraic sets, and
computing the topology of real polynomial curves and surfaces.
Technically, ``a CAD'' is a very specific kind of decomposition of
real Euclidean space, but pieces of theory and algorithms surrounding
CAD get applied to a number of problems and algorithms that never
construct ``a CAD'' in this technical sense.  So while this paper is
about improved theory and algorithms for CAD, it is hoped that these
new results will be applicable in these other areas, not just in
defining and computing a full CAD.  This paper's contribution is a new
theoretical foundation for CAD that
improves on the state of the art, that sheds light on (and,
potentially, unifies) the two main current approaches to CAD, and
which we hope will provide a foundation that is more amenable to future improvements
to CAD algorithms.

\subsection{A very brief history of CAD projection}
A set of polynomials in $n$ variables implicitly defines a
decomposition of $n$-dimensional
Euclidean space into the maximal connected regions in which the signs of the polynomials are constant.
We refer to this as the \emph{natural decomposition} defined by a set of polynomials.
If we consider a formula consisting of boolean combinations of sign constraints on polynomials,
the natural decomposition defined by those polynomials is adapted to the solution set of
the formula --- meaning that each region in the decomposition is either entirely in the solution
set, or entirely out.  A finite collection of points that includes at least one point from each
of these regions provides a useful \emph{explicit} representation of the formula's solution set.
For example, evaluating the formula at each point answers the satisfiability question.
The subject of this paper is Cylindrical Algebraic Decomposition (CAD), which is one algorithm that
provides such a set of points. Other algorithms exist, for example critical point 
and roadmap algorithms \cite{GrigorevVorobjov1988,
Renegar1992,
Canny1993,
BasuPollackRoy1996,
BasuPollackRoy1997,
BankGiustiHeintzMbakop1997,
RouillierRoySafeyElDin2000,Basu}.  However, CAD does a lot more than simply produce these points and,
while expensive, it has nice properties that make it useful for many tasks.

CAD was introduced in the early 1970s by George Collins \cite{collins1975}.  In its original form, the main
idea is to augment the set of input polynomials through an iterative process called
\emph{projection}.  Note that projection requires choosing a fixed ordering of the $n$ variables, and
we associate the axes of $n$-dimension Euclidean space to those variables in the same order.
When the projection process completes, the natural decomposition defined by the new, augmented set of polynomials
satisfies some very strong structural properties: (1) each region is a cell (in the topological sense),
and (2) for any two such cells, and any $k \in \{0,1,\ldots,n\}$, the projections of the cells onto $k$-space
are either identical or disjoint (this is sometimes referred to as being \emph{cylindrically arranged}).
These properties mean, among other things, that (a) a finite collection of \emph{sample points}, exactly
one per cell, can be constructed solely by isolating the real roots of univariate polynomials, each of
which is a partial evaluation of a polynomial from the augmented set (this process is called \emph{lifting}),
and (b) the collection of polynomials from the augmented set that have positive degree only in the first
$k$ variables in the variable order defines a CAD of $\realring^k$ that is adapted to the projection onto
$\realring^k$ of any of the cells of the full CAD.  Note that property (b), in particular, is the basis of
using CAD not only for satisfiability, but for \emph{quantifier elimination} as well.

Collins's approach, described above, relies on the zero sets of polynomials to define the boundaries
of cells.  For polynomials that appear in constraints from the input formula, this makes sense, as the zeros of
constraint polynomials define the boundaries between regions in which the input formula is true or false.
However, for polynomials that are added during the projection process, it is desirable (from an
efficiency perspective) to add fewer polynomials, but to make stronger use of them in defining boundaries
between regions.  McCallum%%\cite{}
, and later Lazard %\cite{}
pioneered approaches that consider
not only whether a polynomial is zero at a point, but also the "degree
of zero-ness" of the polynomial at that point%\chris{I have to add some citations!}
.  In the univariate
case, we have multiplicities of roots as a natural notion of "degree of zero-ness".  In the multivariate case,
there are different options.  McCallum's approach views polynomials as analytic functions,
and uses the \emph{order} of a polynomial at a point to describe different "degrees of zero-ness".
Lazard developed a special valuation (the \emph{Lazard Valuation}) to give a different notion of
"degree of zero-ness".  In both cases, these approaches produce fewer
polynomials in the projection process, but make stronger use of them
in defining the cells of a CAD.

A detailed comparison of the two approaches is outside the scope of
this introduction but, roughly speaking, the situation is as follows.
McCallum's method is simpler,
relies on a standard concept (the order of an analytic function), but
is incomplete, in that there are sets of input polynomials for which
the method is unable to construct a CAD --- though, importantly, the
method detects when this happens.  Lazard's method is more complex (as
seen by the fact that whether or not the method is actually correct
was an open problem for over 20 years after it was proposed), relies
on a non-standard concept (the Lazard valuation), but is complete.

\subsection{Contributions}
This paper makes the following contributions:
\begin{enumerate}
    \item We develop the notion of the ``restricted order'' of a function $f$ at a point in an analytic submanifold~$R$. It is simply the order of the expression of $f$ in \emph{local coordinates} of $R$.  Although not
as standard as the notion of order, we argue that it is entirely natural
in the setting of CAD, where we are interested in functions whose
domains are (not necessarily open) CAD cells.
   \item We develop a new CAD theory analogous to McCallum's, but with ``restricted
order'' taking the place of ``order''. Intuitively, McCallum's results are based on the (global) order invariance of a function $f \in C^\omega(U)$ on an analytic submanifold $S \subseteq U$, where $U \subseteq \R^n$ is open. 
Considering the expression of $f$ in local coordinates of $S$ is usually pointless; it is the zero function, as soon as the order of $f$ is not zero. We thus introduce the notion of \emph{restricted order supporting submanifold} $R$, that is a manifold containing $S$, where $f$ is non-zero, and is restricted order invariant on $S$ with respect to $R$. This enables us to import order-based results as soon as we can locally ensure the existence of such a submanifold (see Section \ref{sec:restricted-order}).

This new theory has advantages as demonstrated by, for example, Theorem~\ref{thrm:McCallumPseudo-Restricted} and
Corollary~\ref{corollary:BetterMcCallum}, which give a projection
result analogous to, but stronger than, McCallum's fundamental
projection result.

\item We introduce the notion of ``compatibility'' of a function $f$ with a CAD cell $C$, which can be seen as a mild assumption to control the "degrees of zero-ness", and can also be seen as a generalization of the notion of
\emph{delineability} (a fundamental concept in CAD, which is defined
in later sections). The initial motivation is to deal with nullification in a framework that happens in CAD theory, where a projection polynomial $f$ (for instance an iterated discriminant) factorizes as a product of functions of lower levels $f=f_1\cdots f_p$ and these functions are all sign-invariant on $C$ and delineable at their own level, on the respective projection of $C$. In Section \ref{sec:compatibility}, we build an inductive definition in order to capture these situations and we are able to prove that compatibility implies the local existence of a restricted order supporting submanifold. We show that compatibility is a key concept tying
together algorithmic pre and post conditions, see for instance Corollary \ref{cor:final} states that the compatibility of the
discriminant of $f$ with a cell implies the delineability of $f$ over that cell.

\end{enumerate}

Moreover, it is our hope that the present work will be the foundation of future work
connecting McCallum's approach and Lazard's approach in order to
arrive at a complete, but still relatively simple, projection theory for CAD.
\section{Background and notation}
In this section, we recall the relevant definitions and results from the literature that we will use as we continue, to ensure the paper is self-contained and to set convenient notation.

We consider $k,n\in\N^*$ such that $k\leqslant n$. We set $[k]=\{1,\ldots,k\}$ and we denote by $\pi_{[k]}$ the projection of $\R^n$ to $\R^k$ defined as usual by $\pi_{[k]}(x_1, \ldots, x_n) = (x_1, \ldots, x_k)$. For every $\textbf{x} = (x_1, \ldots, x_n)\in \R^n$, we also denote by $\textbf{x}_{[k]}$ the tuple $\pi_{[k]}(\textbf{x})$. Observe that $x_k \in \R$ but $\textbf{x}_{[k]} \in \R^k$. Moreover we set $\R^0 = \{0\}$, and define $\pi_0$ to be the constant function given by $0$.

\subsection{Embedded analytic submanifolds and parametrizations}
In this work, we will mainly consider functions defined over embedded analytic submanifolds, and in particular over CAD cells of $\R^n$. 
\begin{definition}\label{def:submanifold}
An analytic local parametrization of a set $S\subseteq \R^n$ around $\textbf{p}\in S$ is a pair $(U,\psi)$ where $U$ is an open set of some $\R^d$ and $\psi\colon U\to\R^n$ is an analytic map that has constant rank $d$ on $U$ ($\psi$ is an immersion), such that $\psi(U)$ is an open set in $S$ containing $\textbf{p}$ and $\psi$ defines a homeomorphism from $U$ to $\psi(U)$.
An embedded analytic submanifold of $\R^n$ is a set $S\subseteq \R^n$ such that for every $\textbf{p}\in S$, there exists an analytic local parametrization of $S$ around $\textbf{p}$.  
\end{definition}

If $S_1$ and $S_2$ are analytic submanifolds, recall that a map $f:S_1\to S_2$ is analytic if it has an expression in local coordinates around each point $\textbf{s}\in S_1$ that is analytic. We denote by $C^\omega(S)$ the ring of analytic functions from $S$ to $\R$.

As we continue, unless otherwise stated, all the manifolds we consider are embedded analytic submanifolds of $\R^n$. We will also sometimes write "parametrization" instead of "local analytic parametrization". Also, these definitions extend when $d=0$, with the open set $U=\R^0=\{0\}$. We will mainly consider connected submanifolds. In this case, if $d=0$, $S$ is reduced to a singleton and any function defined on $S$ is analytic. 

\subsection{The $\odot$ notation and CAD cells}
In this section we define the notion of a CAD cell.  This requires defining "sections" and "sectors".  These are established notions in CAD theory, but we make use of a shorthand notation to denote section and sector much more easily (see for instance \cite{binyamini2019complex}). Sectors and sections over a CAD cell or more generally over a submanifold are defined by a construction that is close to a direct product, but is not exactly a direct product. Therefore, we use the symbol $\odot$ rather than the symbol $\times$.

\begin{definition}\label{def:definition2.1}
    Let $S$ be an embedded analytic submanifold of $\R^n$.
    \begin{enumerate}
        \item  For $\alpha \in C^\omega(S) \cup \{-\infty\}, \beta \in C^\omega(S) \cup \{+ \infty\}$ such that $\alpha < \beta$ on $S$, the analytic sector with base $S$, lower bound $\alpha$ and upper bound $\beta$ is the set
    $$S \odot (\alpha,\beta) = \{(\textbf{x},y)\in\R^{n+1} \; | \; \textbf{x} \in S, \alpha(\textbf{x}) < y < \beta(\textbf{x})\}.$$ 
        \item For $\gamma \in C^\omega(S)$, the analytic section with base $S$ and bound $\gamma$ is the set
    $$S \odot \{\gamma\} = \{(\textbf{x},y)\in\R^{n+1} \; | \; \textbf{x} \in S,  y = \gamma(\textbf{x})\},$$
    i.e. $S \odot \{\gamma\}$ is simply the graph of $\gamma$.
    \end{enumerate}
    We also adopt the conventions $\R^0 \odot (\alpha,\beta) = (\alpha,\beta)$ and $\R^0 \odot \{\gamma\} = \{\gamma\}.$
\end{definition}
As we continue, unless otherwise stated, when we write $S\odot (\alpha,\beta)$ or $S\odot \{\gamma\}$, $S$ is assumed to be an embedded analytic submanifold, $\alpha \in C^\omega(S) \cup \{-\infty\}, \beta \in C^\omega(S) \cup \{+ \infty\}, \gamma \in C^\omega(S)$ and $\alpha < \beta$ on $S$. 
\begin{definition}\label{def:CADcell}
    An (analytic) CAD cell $C$ of $\R^n$ is a subset of $\R^n$ built by induction as follows: if $n = 0$, then $C = \R^0$, otherwise $\pi_{[n-1]}(C)$ is an analytic CAD cell of $\R^{n-1}$ and $C$ is an analytic section or sector with base $\pi_{[n-1]}(C)$.
\end{definition}

\subsection{Partial evaluation and nullification}
Throughout this work, we use a handy notation (see \cite{ProjDel}) for partial evaluation.
\begin{definition}\label{def:eval}
Let $V\subseteq \R^n$, $f:V\to \R$ and $\textbf{x}\in \pi_{[k]}(V)$ for some $k \in [n]$. We define the set $$E_{\textbf{x}}V = \{\textbf{y}\in \R^{n-k}:(\textbf{x},\textbf{y})\in V\},$$ and the function
$$E_{\textbf{x}}f : E_{\textbf{x}}V \to \R : \textbf{y} \mapsto f(\textbf{x},\textbf{y}).$$
\end{definition}
An important concept in CAD theory is what is known as "nullification".  Since its terminology can be confusing, we define it particularly precisely.
\clearpage
\begin{definition}\label{def:nullifies}
    Let $V \subseteq \R^{n}, f : V \to \R$ and $S \subseteq \pi_{[k]}(V)$ for some $k \in [n]$. We say that
    \begin{enumerate}
        \item $f$ nullifies, or is nullified, at $\textbf{s} \in S$ if $E_{\textbf{s}}f = 0$ in $E_{\textbf{s}}V$.
        \item $f$ always nullifies on $S$ if for every $\textbf{s} \in S$, $f$ nullifies at $\textbf{s}$.
    %     , that is
    % $$\forall \textbf{x} \in C, E_{\textbf{x}}P = 0 \text{ (in $\R[x_n]$)}.$$
        \item $f$ never nullifies on $S$ if for every $\textbf{s} \in S$, $f$ does not nullify at $\textbf{s}$.
    %     , that is
    % $$\forall \textbf{x} \in C, E_{\textbf{x}}P \neq 0 \text{ (in $\R[x_n]$)}$$
        \item $f$ is nullification-invariant on $S$ if either $f$ always nullifies on $S$, or $f$ never nullifies on $S$.
    \end{enumerate}
\end{definition}
Note that these properties may appear under different names in the literature. For instance, the fact that $f$ always nullifies on $S$ is expressed in \cite{McCallum1998} by saying that $f$ vanishes identically on $S$. Similarly, the fact that $f$ never nullifies on $S$ is expressed in \cite{Brown2001} by saying that $f$ vanishes identically at no point in $S$. Moreover, the nullification-invariance is called null-invariance in Definition 3.10 and Proposition 3.11 of \cite{McCallumHong2016} and coincides with ours when $k = n-1$ and $S$ is connected.

Finally, we also use the negations of these properties in this paper. To avoid any ambiguity, we emphasize that saying that $f$ does not always nullify on $S$ means that there exists $\textbf{s} \in S$ such that $f$ does not nullify at~$\textbf{s}$. This is not equivalent to saying that $f$ never nullifies on $S$.

\subsection{Real pseudo-polynomials and delineability}

In the following sections, we study polynomials restricted to certain embedded analytic submanifolds. Working with the corresponding local parametrizations leads us naturally to consider real \emph{pseudo-polynomials}, as a generalization of polynomials, and to extend the standard CAD notion of \emph{delineability} to include them.

\begin{definition}\label{def:pseudopoly}
Let $U$ be an open subset of $\R^{n-1}$. A real pseudo-polynomial over $U$ is an element of $C^\omega(U)[x_n]$. In other words, it is a polynomial in $x_n$ whose coefficients are real-valued analytic functions defined on $U$. 
\end{definition}
Observe that if $f$ is a pseudo-polynomial over $U\subseteq \R^{n-1}$, then for every $\textbf{x}\in U$, $E_{\textbf{x}}f$ belongs to $\R[x_n]$ and we can therefore consider its degree. We say that $f$ is degree invariant on a subset $S$ of $U$ if the degree of $E_{\textbf{s}}f$ (in $x_n$) does not depend on $\textbf{s}\in S$.

An important notion in CAD theory is the delineability of $f$ over $S$. Informally, delineability captures the well-behaved nature of the roots of $f$ within the cylinder $S \times \mathbb{R}$. In particular, if $S$ is a CAD cell and if $f$ is delineable over $S$, then the sections and sectors induced by these roots are themselves CAD cells.

\begin{definition}[\cite{collins1975, McCallum1988}]\label{def:del}
    Consider an open subset $U$ of $\R^{n-1}$, a real pseudo-polynomial $f\in C^\omega(U)[x_n]$, a connected embedded analytic submanifold $S$ of $\R^{n-1}$ contained in $U$.
    We say that $f$ is \emph{(analytic) delineable} over $S$ if there exist $K \in \N$ and some analytic functions $\theta_1, \ldots, \theta_K: S \to \R$ such that:
        \begin{enumerate}
            \item The set of zeros of $f$ in $S \times \R$ is the disjoint union $\bigsqcup_{l=1}^K S \odot \{\theta_l\}$.
            \item For every $l \in \{1,\ldots, K\},$ there exists $\mu_l \in \N^*$ such that the multiplicity of the root $\theta_l(\textbf{x})$ of $E_{\textbf{x}}f$ is $\mu_l$, for every $\textbf{x} \in S$. 
        \end{enumerate}
        We say that $\theta_1,\ldots,\theta_K$ are the \emph{(analytic) real root functions} of $f$ over $S$ with corresponding multiplicities $\mu_1, \ldots, \mu_K$. 
        The graph of $\theta_l$ is called a real $f$-\emph{section} over $S$.
\end{definition}

\begin{remark}
    These definitions can be readily extended to define pseudo-polynomials over an embedded analytic submanifold $R\subseteq \R^{n-1}$: these are simply elements of $C^\omega(R)[x_n]$. The notion of analytic delineability for such pseudo-polynomials is defined accordingly.
\end{remark}

\subsection{Order of vanishing}

Our work is based on theorems concerning delineability that rely on the order of vanishing of functions (discriminants, resultants, coefficients, ...) pioneered by S. McCallum. We first recall the notion of order for analytic functions, which is standard, and can be found for instance in \cite[Subsection 2.3]{McCallumThesis}. 
\begin{definition}\label{def:order}
    Let $U$ be an open subset of $\R^n$, $\textbf{p} \in U$ and $f : U \to \R$ be a non zero analytic function.  
    The order (of vanishing) of $f$ at $\textbf{p}$ is at least $k\in\N$ if all the partial derivatives of order $\ell<k$ of $f$ vanish at $\textbf{p}$. Then $f$ has order $k$ at $\textbf{p}$ if it has order at least $k$ and not at least $k+1$. The order of $f$ at $\textbf{p}$  is denoted by $\text{ord}(f,\textbf{p})$. By convention, the order of $0$ is $+\infty$.
\end{definition}
As we continue, we need a few technical results concerning the order of analytic functions.
\begin{theorem}[Theorem 2.3.1 of \cite{McCallumThesis}]\label{thrm:ineqOrder}
    Let $U \subseteq \R^n$ and $V \subseteq \R^m$ be open sets, let $G : U \to V$ be an analytic map and let $f : V \to \R$ be an analytic function. Then, for every point $\textbf{p}$ of $U$,
    \[\text{ord}(f, G(\textbf{p})) \leqslant \text{ord}(f\circ G, \textbf{p}).\]
\end{theorem}

%\lucas[inline]{It seems that we only need the next result in the univariate case. In this case, this is a direct application of Leibniz rule...}
Using the definition of the order and the formula for partial derivatives of a product, or using Taylor expansions, it is not difficult to prove the following classical result on the order of products.
\begin{lemma}\label{lemma:ordmult=sommord}
If $f$ and $g$ are analytic functions defined on an open set $U$, then for $\textbf{p}\in U$ we have 
\[\ord(fg,\textbf{p}) = \ord(f,\textbf{p}) + \ord(g,\textbf{p}).\] 
\end{lemma}
It is thus clear that if the orders of $f$ and $g$ remain constant on a subset, then so does the order of $fg$. The converse is true under a suitable hypothesis.
\begin{lemma}[Lemma A.3 of \cite{McCallum1988}]\label{lemma.A3McCallum1988}
    Let $f$ and $g$ be analytic functions defined on a connected open subset $U$ of $\R^n$, and assume that neither $f$ nor $g$ vanishes identically. Let $S$ be a connected subset of $U$. Then $fg$ is order-invariant in $S$ if and only if both $f$ and $g$ are order-invariant in $S$.
\end{lemma}

Lemma 4.4 of \cite{McCallumPP2019}, recalled below, establishes a link between the order of an analytic multivariate function along some hyperplane, and the (univariate) order of its evaluation. 

\begin{lemma}[Lemma 4.4 of \cite{McCallumPP2019}]\label{lemma:4.4MPP}
Let $\mu \in \N^*$, $U \subseteq \R^{m}$ be an open set, $I \subseteq \R$ be an open interval containing $0$ and $F \in C^\omega(U \times I) \setminus \{0\}$. For every $\textbf{u} \in U$, the following assertions are equivalent:
\begin{enumerate}[(1)]
         \item There exists a neighbourhood $U'$ of $\textbf{u}$ in $U$ such that for every $\textbf{u}' \in U'$, we have $\ord(E_{\textbf{u}'}F,0) = \mu$.
        \item There exist a neighbourhood $U' \times I'$ of $(\textbf{u},0)$ in $U \times I$ and $N' \in C^\omega(U' \times I')$ such that 
        \begin{itemize}
            \item $N'(\textbf{u},0)\neq0$;
            \item $F(\textbf{u}',t) = t^\mu N'(\textbf{u}',t)$ for every $(\textbf{u}',t) \in U' \times I'$.
        \end{itemize}
        \item There exists a neighbourhood $U'$ of $\textbf{u}$ in $U$ such that for every $\textbf{u}' \in U'$, we have $\ord(F,(\textbf{u}',0)) = \mu$.
    \end{enumerate}    
\end{lemma}
The version of the lemma stated above is actually a direct corollary of Lemma 4.4 of \cite{McCallumPP2019}. The only difference is that we do not work only at the origin $\textbf{0} \in \R^{m}$, but more generally at some $\textbf{u} \in \R^{m}$.

\subsection{Order-based results}\label{sec:litterature}
Here we recall the main theorems that make use of the order (Definition \ref{def:order}) to study delineability. We start with the theorem relating the delineability and the order invariance of the discriminant. The first classical theorem is  \cite[Theorem 2]{McCallum1998} and is stated for $n$-variate polynomials. However, we will need a version of this theorem for $n$-variate real pseudo-polynomials.

\begin{theorem}[Theorem 7.1 of \cite{McCallum2001}]\label{thrm:McCallumPseudo} %\lucas{This theorem was pointed out by Scott McCallum to Chris Brown in an email from 19/12/24.}
    Let $n \geqslant 2$. Consider a connected open subset $U$ of $\R^{n-1}$, a real pseudo-polynomial $f\in C^\omega(U)[x_n]$ of positive degree (in $x_n$) and a connected embedded analytic submanifold $S$ of $\R^{n-1}$ contained in $U$.  Assume that $f$ is degree-invariant on $S$ and does not always nullify on $S$. If the discriminant $D$ of $f$ does not vanish identically on $U$ and is order invariant on $S$, then $f$ is analytic delineable on $S$ and is order-invariant in each of its sections over $S$.
\end{theorem}

\begin{remark}
    In the statement of Theorem 7.1 of \cite{McCallum2001}, $S$ is assumed to be connected, and conclusions are drawn using the connectedness of $S \cap U$, which does not necessarily follow from the connectedness of $S$. So in our restatement we have made explicit the assumption that $S \subseteq U$. We also add the assumption that $U$ is connected. There are simple counterexamples otherwise. 
\end{remark}

We also recall two other useful results that one can find in the work of C. Brown, H. Hong and S. McCallum, using our notation.

\begin{theorem}[Theorem 3.1 of \cite{Brown2001}]\label{thrm:3.1Brown2001}
    Let $n\geqslant 2$, $f \in \R[\textbf{x},x_n]$ be a real polynomial of positive degree (in $x_n$) whose discriminant $D$ is nonzero in $\R[\textbf{x}]$. Let $S$ be a connected analytic submanifold of $\R^{n-1}$ on which $D$ is order-invariant, the leading coefficient of $f$ is sign-invariant, and such that $f$ never nullifies on $S$. Then $f$ is degree-invariant on $S$.
\end{theorem}

\begin{lemma}[Lemma 3.12 of \cite{McCallumHong2016}]\label{lemma:3.12McCallumHong}
    Let $n \geqslant 2$, $f\in \R[\textbf{x},x_n]$ be a real polynomial of positive degree (in $x_n$) whose discriminant $D$, leading coefficient $l$ and trailing coefficient $t$ are nonzero in $\R[\textbf{x}]$. Let $S$ be a connected submanifold of $\R^{n-1}$ on which $D$, $l$ and $t$ are all order-invariant. Then $f$ is nullification-invariant on~$S$. 
\end{lemma}

\begin{remark}\label{rem:adaptation-pseudopoly}
    Note that both previous results can be readily adapted to real pseudopolynomials $f \in C^\omega(U)[x_n]$. %See (V3, section 3.2.2). 
    For the first one, the idea is to use Theorem \ref{thrm:McCallumPseudo} when needed in the proof, instead of the corresponding theorem for polynomials. For the second one, the proof in \cite{McCallumHong2016} directly considers some real pseudo-polynomials via some change of coordinates. It remains the same if we start with real pseudo-polynomials instead of polynomials.
\end{remark}

\section{Restricted order and generalisation of the classical results}\label{sec:restricted-order}

In this section, we introduce an extension of the notion of order of vanishing to analytic functions whose domain is an analytic submanifold. In McCallum's projection theory, the global order of vanishing was considered for polynomials and analytic functions defined on open subsets. Our goal is to apply these results in local coordinates (in some intuitive sense, considering only the relevant derivatives), and this naturally leads us to consider the restricted order (see Subsection \ref{sub:restricted-order}). However, starting with a CAD cell $C$ and a function $g$ (for instance, some discriminant or coefficient) defined in some set containing $C$ and vanishing on $C$, the local expression of $g$ in coordinates of $C$ is the zero function, and we cannot use the classical order-based results. To overcome this obstacle, we introduce the notion of restricted order supporting submanifold, where $g$ does not vanish identically, and where we can use order-based results in local coordinates, using the restricted order of vanishing of $g$ with respect to $R$. Using these supporting submanifolds enables us to work in coordinates and to adapt several order-based results from the literature, as presented in Section \ref{subsec:resticted-order-improvements}.

\subsection{Restricted order}\label{sub:restricted-order}

     Here we define the key notion of the $R$-restricted order of $f \in C^\omega(U)$, where $U \subseteq \R^n$ is open and $R$ is an embedded analytic submanifold contained within $U$.  This definition relies on the following lemma.

\begin{lemma}\label{lemma:licit}
    Let $R$ be a embedded analytic submanifold of $\R^n$, $\textbf{p} \in R$ and $F \in C^\omega(R)$. If $(V, \psi)$ and $(V', \psi')$ are two local analytic parametrizations of $R$ about $\textbf{p}$, then
    \[\text{ord}(F\circ\psi,\psi^{-1}(\textbf{p})) = \text{ord}(F\circ\psi',\psi'^{-1}(\textbf{p})).\]
\end{lemma}
\begin{proof}
    The proof is a direct application of Theorem \ref{thrm:ineqOrder} (Theorem 2.3.1 of \cite{McCallumThesis}) with the (analytic) transition map $G = \psi^{-1} \circ \psi' : \psi'^{-1}(\psi(V) \cap \psi'(V')) \to \psi^{-1}(\psi(V) \cap \psi'(V'))$. We obtain
    \begin{align*}
        \text{ord}(F \circ \psi, \psi^{-1}(\textbf{p})) &= \text{ord}(F \circ \psi, (\psi^{-1} \circ \psi') \left(\psi'^{-1}(\textbf{p})\right))  \\
        &\leqslant \text{ord}(F \circ \psi \circ (\psi^{-1} \circ \psi'), \psi'^{-1}(\textbf{p})) \\
        &= \text{ord}(F \circ \psi', \psi'^{-1}(\textbf{p})).
    \end{align*}
    The conclusion follows by symmetry. 
\end{proof}
With this lemma in hand, we are ready to define the order of an analytic function restricted to an analytic submanifold.   The definition is based on the global order of a function involving a parameterization, and the previous lemma plays a crucial role, because it shows that this global order is the same regardless of which particular parameterization is used.
\begin{definition}
    Let $U \subseteq \R^n$ be an open set containing an embedded analytic submanifold $R$ of $\R^n$, $\textbf{p} \in R$, $F \in C^\omega(R)$ and $f \in C^\omega(U)$.  
    \begin{enumerate}
        \item The order $\text{ord}(F,\textbf{p})$ of $F$ at $\textbf{p}$ is $\text{ord}(F\circ\psi,\psi^{-1}(\textbf{p}))$ where $(V, \psi)$ is any analytic local parametrization of $R$ about $\textbf{p}$.
        \item The $R$-restricted order $\text{ord}_R(f,\textbf{p})$ of $f$ at $\textbf{p}$ is $\text{ord}(f|_R,\textbf{p})$.
    \end{enumerate}
\end{definition}

A notion similar to, but less general than, the concept of restricted order defined above can be found in the preliminary draft \cite[Definition 3]{EDM2026}, where the $R$-restricted order is considered when $R$ has codimension~$1$. The authors of \cite{EDM2026} acknowledge the priority and greater generality of our definition, which was presented informally by one of the present paper's authors at SYNASC 2023 in a talk attended by the authors of \cite{EDM2026}.

\subsection{Some tools to ensure delineability}

We present here some results useful to deal with delineability (see Definition \ref{def:del}) in the proofs of Section \ref{subsec:resticted-order-improvements}. The first one enables us to deduce the delineability of a polynomial throughout a connected submanifold by showing delineability in a neighbourhood of each point of this submanifold. This leads to the notion of local delineability. The second result considers some change of coordinates, or parametrizations, and shows that delineability is preserved under the corresponding pullback operations. 

\begin{definition}
    Let $n \geqslant 2$. Consider an open subset $U$ of $\R^{n-1}$, a real pseudo-polynomial $f\in C^\omega(U)[x_n]$ of positive degree and a connected embedded analytic submanifold $S$ of $\R^{n-1}$ contained in $U$. We say that $f$ is locally analytic delineable on $S$ if for every $\textbf{s} \in S$, there exists an open neighbourhood $N_{\textbf{s}}$ of $\textbf{s}$ in $S$ such that $f$ is analytic  delineable on $N_{\textbf{s}}$.%\lucas[inline]{Say somewhere that we drop the "analytic" word when we consider delineability above embedded analytic submanifolds. Take this opportunity to say that all submanifolds considered here are embedded analytic submanifolds of some $\R^d$, and simplify all the statements.}
\end{definition}
\begin{lemma}\label{lemma:local-delineability}
    Let $n \geqslant 2$. Consider an open subset $U$ of $\R^{n-1}$, a real pseudo-polynomial $f\in C^\omega(U)[x_n]$ of positive degree and a connected embedded analytic submanifold $S$ of $\R^{n-1}$ contained in $U$. If $f$ is locally analytic delineable on $S$, then $f$ is analytic delineable on $S$.
\end{lemma}
\begin{proof}
    By assumption, for all $\textbf{s} \in S$, $f$ is delineable on some neighbourhood $N_{\textbf{s}}$ of $\textbf{s}$ in $S$. We denote by $\theta_1^{\textbf{s}}, ..., \theta_{K(\textbf{s})}^{\textbf{s}}$ (with $K(\textbf{s}) \in \N$) the real root functions of $f$ over $N_{\textbf{s}}$, with corresponding multiplicities $\mu_1^{\textbf{s}}, \ldots, \mu_{K(\textbf{s})}^{\textbf{s}} \in \N^*$.
    The idea to define global root functions of $f$ on $S$ is to glue together the corresponding root functions defined on each $N_{\textbf{s}}$. We start by (a) verifying that the number of distinct real roots of $E_{\textbf{x}}f$ is independent of $\textbf{x} \in S$. Then, we show that (b) the corresponding locally defined root functions glue together to define analytic functions. Finally, we show that (c) the condition on the multiplicities is satisfied. 
    \begin{enumerate}[(a)]
        \item For every $\textbf{x}\in N_{\textbf{s}}$, the number of distinct real roots of $E_{\textbf{x}}f$ is equal to $K(\textbf{s})$. 
        Hence this number of real roots defines a locally constant function 
         $K$ sending $\textbf{s} \in S$ to $K(\textbf{s})$. Since $S$ is connected, $K$ is constant, and it is equal to the number of distinct real roots of $E_{\textbf{x}}f$ for every $\textbf{x} \in S$.
    
        \item 
        For all $\textbf{s}, \textbf{t} \in S$ and $k \in \{1, \ldots, K\}$, if $\textbf{x} \in N_{\textbf{s}} \cap N_{\textbf{t}}$, then $\theta_k^{\textbf{s}}(\textbf{x}) = \theta_k^{\textbf{t}}(\textbf{x})$ since it is the $k^{\text{th}}$ root of $E_{\textbf{x}}f$. For every $k \in \{1, \ldots, K\}$, we define
        \[\theta_k : S \to \R : \textbf{s} \mapsto \theta_k^{\textbf{s}}(\textbf{s}).\]
        These functions are analytic on $S$ since they coincide with analytic functions on a neighbourhood of each point $\textbf{s} \in S$ (for $\mathbf{x}\in N_{\mathbf{s}}$, we have indeed $\theta_k(\mathbf{x})=\theta_k^{\textbf{x}}(\textbf{x})=\theta_k^{\textbf{s}}(\textbf{x})$). The set $f^{-1}(\{0\})$ is then the disjoint union of graphs of these functions since for every $\mathbf{x}\in N_{\textbf{s}}$, the set of zeros of $E_{\mathbf{x}}f$ is exactly given by $\{\theta_1^{\textbf{s}}(\mathbf{x}), \ldots, \theta_K^{\textbf{s}}(\mathbf{x}) \}$, which coincides with $\{\theta_1(\mathbf{x}), \ldots, \theta_K(\mathbf{x})\}$.

        \item For all $k \in \{1, \ldots, K\}$, the multiplicity of $\theta_k(\mathbf{x})$ as a root of $E_{\mathbf{x}}f$ 
        is constant on $N_{\mathbf{s}}$ (where it is equal to $\mu_k^\mathbf{s}$), for every $\mathbf{s}$. It is thus locally constant and therefore constant since $S$ is connected. We denote by $\mu_k$ this constant.
    \end{enumerate}
    This shows that $f$ is delineable on $S$, with real root functions $\theta_1, \ldots,\theta_K \in C^\omega(S)$ and with corresponding multiplicities $\mu_1, \ldots, \mu_K \in \N^*$.
\end{proof}

\begin{definition}\label{def:pullbacks}
    Let $S_1$ and $S_2$ be two embedded analytic submanifolds of some Euclidean spaces and $G : S_1 \to S_2$ be an analytic map. We define the corresponding pullbacks
    \[G^* : C^\omega(S_2) \to C^\omega(S_1) : a \mapsto G^*a=a \circ G\]
    and
   \[G^*_* : C^\omega(S_2)[y] \to C^\omega(S_1)[y] : f \mapsto f \circ (G \times \text{id}), \]
where $\text{id}$ is the identity map of $\R$.
\end{definition}
Note that $G^*_*$ is simply the pullback of the diagonal extension $G \times \text{id}$ of $G$, leaving the last variable unchanged. We precisely use this notation to emphasize that in this pullback, the last variable $y$ (sometimes also denoted by $x_n$) is unchanged, as it will be crucial as we continue. Note that the definition simply means that for $f\in C^\omega(S_2)[y]$, $\mathbf x\in S_1$ and $y\in \R$, we have $(G_*^*f)(\mathbf{x},y)=f(G(\mathbf{x}),y).$

\begin{lemma}\label{lemma:delPullback} 
    Let $S_1$ and $S_2$ be two analytic submanifolds, $f \in C^\omega(S_2)[y]$ and $G : S_1 \to S_2$ be an analytic map. If 
    $f$ is delineable over $S_2$ with real root functions $\theta_1, \ldots, \theta_K$ with corresponding multiplicities $\mu_1, \ldots, \mu_K$, then $G^*_* f$ is delineable over $S_1$ with real root functions $G^*\theta_1, \ldots, G^*\theta_K$ with the same corresponding multiplicities. If $G : S_1 \to S_2$ is an analytic diffeomorphism, then the converse is true.
\end{lemma}
\begin{proof}
    This follows readily from the two following observations. First, we have $(\textbf{x},y) \in (G^*_*f)^{-1}(\{0\})$ if and only if $(G(\textbf{x}),y) \in f^{-1}(\{0\})$. Secondly, for all $\textbf{x} \in S_{1}$, we have $E_{\textbf{x}}G^*_*f = E_{G(\textbf{x})}f$ in $\R[y]$.
\end{proof}

\subsection{Restricted-order supporting submanifolds}\label{subsec:resticted-order-improvements}
We now proceed to define the concept of restricted order supporting submanifold around a point in a submanifold $S$. This concept enables us to adapt the order-based results (most of which are recalled in Section \ref{sec:litterature}) %Theorem \ref{thrm:McCallumPseudo}, Theorem \ref{thrm:3.1Brown2001} and Lemma \ref{lemma:3.12McCallumHong}
assuming the local existence of some appropriate restricted-order supporting submanifolds. The idea to obtain these new results is to apply the classical ones in local coordinates, by verifying that the needed hypotheses are fulfilled.

\begin{definition}\label{def:supportingsub}
    Let $S$ and $T$ be embedded analytic submanifolds of $\R^n$ such that $S \subseteq T$, $\textbf{s} \in S$ and $f \in C^\omega(T)$. We say that a connected embedded analytic submanifold $R$ of $\R^n$ contained in $T$ is a restricted-order supporting submanifold for $f$ and $S$ around $\textbf{s}$ if
    \begin{enumerate}[(1)]
\item $R \cap S$ is a neighbourhood of $\textbf{s}$ in $S$;%is a connected\todo{Once again, do we really need the connectedness?} open neighbourhood of $\textbf{s}$ in $S$;
\item  $f|_R \neq 0$ in $C^\omega(R)$ and the $R$-restricted order of $f$ is invariant on $R \cap S$.
\end{enumerate}
\end{definition}

\begin{example}
Consider the polynomial $f(x_1,x_2,x_3) = x_3^2 - (x_1-x_2)(x_1^2+x_2^2-1)$ and the submanifold $S \subseteq \R^3$ defined by $
x_1^2+x_2^2-1=0,\ x_2>0,\ x_3=0$. Here, $S$ is simply the upper half of the unit circle in the plane $x_3=0$.
We observe that the function $f$ is not order invariant on $S$. Indeed, it has order one at every point of $S$, except at $\textbf{p} = \left(\sqrt{2}/2,\sqrt{2}/2,0\right)$,
where it has order two.
Moreover, the restriction of $f$ to $S$ is identically zero, so the order of the restriction $f|_S$ does not provide any useful information about the order of $f$ along $S$. This illustrates the need for the notion of a restricted-order supporting submanifold for $f$ and $S$. We consider for instance the the half-cylinder $R \subseteq \R^3$ of equations $x_1^2+x_2^2-1=0,\ x_2>0$, which is such supporting submanifold for $f$ and $S$ (around every point of $S$). Indeed, $R \cap S = S$ and $f|_R$ is clearly not the zero function. We now compute the $R$-restricted order of $f$ along $S$. We will use the parametrization $(V,\psi)$ of $R$ given by $V = (-1,1) \times \R$ and $\psi(v_1,v_2)=(v_1,\sqrt{1-v_1^2},v_2)$.
By definition, we have $$\ord_R(f,\textbf{s}) = \ord(f \circ \psi,(v_1,v_2)) = \ord(v_2^2,(v_1,v_2))$$ for every $\textbf{s} = \psi(v_1,v_2)$. Since $S = \psi((-1,1) \times \{0\})$, we obtain that $f$ has a constant $R$-restricted order equal to two along $S$. In particular, the $R$-restricted order of $f$ is invariant along $S$, even though its global order is not.

Let us briefly explain the geometric intuition behind this phenomenon. The global order of $f$ is determined by its derivatives in all three coordinate directions. However, the submanifold $R$ is only two-dimensional, and thus has only two independent tangent directions at each point. Consequently, the global order also takes into account derivatives in directions transverse to $R$, which are irrelevant when considering the behaviour of $f$ along $R$.
In the present example, the variation in the global order occurs precisely at $\textbf{p}$ where the first derivatives of $f$ vanish. This change in order is caused by the vanishing of a derivative in a direction normal to $R$. By contrast, the $R$-restricted order only takes into account derivatives in directions tangent to $R$. These are the directions along the unit circle in the $(x_1,x_2)$-plane and the direction parallel to the $x_3$-axis. Intuitively, the restriction of $f$ to $R$ is simply $x_3^2$, its $R$-restricted order is constantly equal to two along $S$.
\end{example}
We start with the adaptation of Theorem \ref{thrm:McCallumPseudo}.
\begin{theorem}%[Improvement of Theorem \ref{thrm:McCallumPseudo}]
\label{thrm:McCallumPseudo-Restricted} 
    Let $n \geqslant 2$. Consider an open subset $U$ of $\R^{n-1}$, a real pseudo-polynomial $f\in C^\omega(U)[x_n]$ of positive degree (in $x_n$) and a connected embedded analytic submanifold $S$ of $\R^{n-1}$ contained in $U$. Assume that $f$ is degree-invariant on $S$ and does not always nullify on $S$. If, for every $\mathbf{s}\in S$, there exists a restricted-order supporting submanifold for $\disc_{x_n}(f)$ and $S$ at $\mathbf{s}$, then $f$ is analytic delineable over $S$.
\end{theorem}
\begin{remark}
McCallum's Theorem \ref{thrm:McCallumPseudo} includes an extra statement regarding the order-invariance of $f$ in its sections over $S$.  We do not need this in our adaptation, because the fact of $f$ being analytic delineable over $S$ implies, on its own, that $f$ is $\left(S\times\R\right)$-restricted order invariant in each of its sections over $S$.  Moreover, analytic delineability captures the simple situation in which $S\times\R$ is a restricted-order supporting submanifold for $f$ at every point in $S\times\R$. 
\end{remark}

\begin{proof}
We will show that $f$ is locally analytic delineable on $S$ and use Lemma \ref{lemma:local-delineability} to conclude that $f$ is analytic delineable throughout $S$. Let $\textbf{s} \in S$ and $R$ be a restricted-order supporting submanifold for $\disc_{x_n}(f)$ and $S$ around $\textbf{s}$. 
\begin{claim}
    We can choose a parametrization $(V,\psi)$ of a connected open neighbourhood $N$ of $\textbf{s}$ in $R$ such that $N \cap S$ is a connected open neighbourhood of $\textbf{s}$ in $S$, and $\widehat{S} = \psi^{-1}(N \cap S)$ is a connected analytic submanifold of $V$. 
\end{claim}
\begin{proof}[Proof of the claim]
By Definition \ref{def:supportingsub}, there exists an open set $\omega_1\subseteq\R^{n-1}$ such that $\textbf{s}\in \omega_1\cap S\subseteq R\cap S$.
Since $R$ is an embedded submanifold, there exists an open set $\omega_2\subset\R^{n-1}$ containing $\textbf{s}$ and an analytic parametrization $(V',\psi')$ of $\omega_2\cap R$. 

Now we refine to achieve connectedness: $\omega_1\cap\omega_2\cap S$ is open in $S$ and contains $\textbf{s}$, so its connected component containing $\textbf{s}$ is open in this set, hence also open in $S$ and therefore reads $\omega_3\cap S$ for some open subset $\omega_3$ of $\R^{n-1}$. We set $N'=\omega_1\cap\omega_2\cap \omega_3\cap R$ and define $N$ as the connected component of $N'$ containing $\textbf{s}$. Then $N$ is open in $N'$ and therefore in $R$. Moreover, $N\cap S=\omega_3\cap S$ is connected because $N'\cap S=\omega_3\cap S$.
Finally, $N$ is an open subset of $\omega_2\cap R$, so $V=\psi'^{-1}(N)$ is open and connected in $V'$ because $\psi'$ is a homeomorphism from $V'$ to $\omega_2\cap R$, and we can set $\psi=\psi'|_V$.

We can show that $\widehat{S}$ admits a local parametrization around each of its points, by using a local parametrization of $S$ and composing it with $\psi^{-1}$. 
\end{proof}
By Lemma \ref{lemma:delPullback}, it is sufficient to show that $\psi^*_*f$ is analytically delineable on $\widehat{S}$, and therefore, to check that the hypotheses of Theorem \ref{thrm:McCallumPseudo} are fulfilled by this function. 

Clearly, $V$ is connected and open in $\R^m$ (with $m$ the dimension of $R$), and $\psi_*^*f$ does not always nullify on $\widehat{S}$. Moreover, $\psi^*_*f \in C^\omega(V)[x_n]$ and has (prior) degree $q$, with $d \leqslant q \leqslant p$, where $p$ is the (prior) degree of $f$, and $d$ is the degree of $f$ on $S$. We can safely assume that $d > 0$ (and hence $q > 0$) since the result is trivial when $d = 0$ (i.e. when $E_{\textbf{x}}f$ is a nonzero constant polynomial in $x_n$ for every $\textbf{x} \in S$ and has therefore no root).
In addition, the degree of $\psi^*_*f$ on $\widehat{S}$ is constantly equal to $d$, since $E_{\textbf{v}}\psi^*_*f(x_n) = E_{\psi(\textbf{v})}f(x_n)$ for every $\textbf{v} \in V$.

We now study $\disc_{x_n}(\psi^*_*f)$. First, we show that $\disc_{x_n}(\psi^*_*f)$ is a non-zero analytic function defined on $V$. Indeed, using the fact that the discriminant with respect to a given degree is invariant by ring homomorphisms, and the formula relating the discriminant with respect to different degrees (see \cite[p. 407]{GKZ}), we have 
\begin{align}\label{eqn:3cases}
    \psi^*\disc_{x_n}(f) = \begin{cases}
        \disc_{x_n}(\psi^*_*f) &\text{ if } q = p,\\
        \psi^*(a_{p-1})^2\disc_{x_n}(\psi^*_*f) &\text{ if } q = p - 1,\\
        0  &\text{ if } q \leqslant p-2,
    \end{cases}
\end{align}
in $C^\omega(V)$, where $a_{p-1} \in C^\omega(U)$ denotes the coefficient of degree $p-1$ of $f$.
The left-hand side is not the zero function of $C^\omega(V)$ (since otherwise $\disc_{x_n}(f)$ would vanish identically on $N$, hence on $R$ by connectedness). It implies that the case $q \leqslant p - 2$ is absurd. In the two other cases, it implies that $\disc_{x_n}(\psi^*_*f) \neq 0$ in $C^\omega(V)$. 
Finally, we show that $\disc_{x_n}(\psi^*_*f)$ is order invariant on $\widehat{S}$ by discussing the two cases of \eqref{eqn:3cases}. The case $q = p$ is trivial by assumption, while the case $q = p - 1$ is solved by a direct application of Lemma \ref{lemma.A3McCallum1988}.
\end{proof}

\begin{example}
    We apply the previous result to illustrate how it can be used on a toy example to deduce delineability, where the original result from McCallum cannot be applied. We consider the monic $4$-variate polynomial $f(\textbf{x}) = x_4^2+x_3^2x_4- (x_1^2-x_2^2)^2$ and the submanifold $S \subseteq \R^3$ of equations $x_1 = x_2 \land x_3 = 0$. Even if the delineability of $f$ on $S$ is obvious, Theorem \ref{thrm:McCallumPseudo} does not apply here since direct computations show that the discriminant $\disc_{x_4}(f)(\textbf{x}_{[3]}) =x_3^4+4(x_1^2-x_2^2)^2$ has order $2$ on $S$, except at the origin, where the order is strictly greater than $2$. 
    
    Here, we show that we can apply Theorem \ref{thrm:McCallumPseudo-Restricted}. We will actually consider a single supporting submanifold $R$ that will be valid for every $\textbf{s} \in S$ (this toy example does not need the extra local existence of such $R$, but this will be useful in the proof of Theorem \ref{thrm:compatible-supporting}). Let $R \subset \R^3$ be parametrized globally by $(\R^2,\psi)$ with $\psi(v_1,v_2) = (v_1,v_1,v_2)$.  This is a restricted-order supporting submanifold for $\disc_{x_4}(f)$ around every point $\textbf{s}$ of $S$ since $S = \psi(\R \times \{0\}) \subset R$, $\disc_{x_4}(f)|_R \neq 0$ and the $R$-restricted order of $\disc_{x_4}(f)$ is constant on $S$. Indeed, by definition, we have $\left(\disc_{x_4}(f) \circ \psi\right)(v_1,v_2) = v_2^4$,  and thus for every $\textbf{s} \in S$, we have $\textbf{s} = \psi(s_1,0)$ and
    $$\ord_R(\disc_{x_4}(f),\textbf{s}) = \ord(v_2^4, (s_1,0)) = 4.$$
    The hypotheses of Theorem \ref{thrm:McCallumPseudo-Restricted} are satisfied, and we obtain that $f$ is delineable on $S$.
\end{example}

\begin{example}
    In the same way, considering the monic $4$-variate polynomial $f(\textbf{x}) = x_4^2+x_2x_4 + x_1x_3$ and the submanifold $S \subseteq \R^3$ of equations $x_2 = 0 \land x_3 = 0$. The delineability of $f$ on $S$ is again obvious, but Theorem \ref{thrm:McCallumPseudo} cannot be applied: the discriminant $\disc_{x_4}(f)(\textbf{x}_{[3]}) =x_2^2-4x_1x_3$ has order $1$ on $S$, except at the origin, where the order is $2$.
    However, we can apply Theorem \ref{thrm:McCallumPseudo-Restricted} by using a single supporting submanifold $R\subset \R^3$ defined as be the plane of equation $x_3 = 0$. This is a restricted-order supporting submanifold for $\disc_{x_4}(f)$ around every point $\textbf{s}$ of $S$: it is parametrized  globally by $(\R^2,\psi)$ with $\psi(v_1,v_2) = (v_1,v_2,0)$, and we have $S = \psi(\R \times \{0\}) \subset R$, $\disc_{x_4}(f)|_R \neq 0$ and the $R$-restricted order of $\disc_{x_4}(f)$ is constant on $S$. Indeed, by definition, we have $\left(\disc_{x_4}(f) \circ \psi\right)(v_1,v_2) = v_2^2$,  and thus for every $\textbf{s} \in S$, we have $\textbf{s} = \psi(s_1,0)$ for some $s_1 \in \R$ and
    $$\ord_R(\disc_{x_4}(f),\textbf{s}) = \ord(v_2^2, (s_1,0)) = 2.$$
    The hypotheses of Theorem \ref{thrm:McCallumPseudo-Restricted} are satisfied, and we obtain that $f$ is delineable on $S$.
\end{example}
\begin{remark}
    Note that the previous example illustrates a situation in which the discriminant is also not Lazard-valuation invariant on $S$ (see \cite{McCallumPP2019} for more details). Consequently, the Lazard machinery cannot be applied to conclude that $f$ is delineable.
\end{remark}

Here are the respective adaptations of Theorem \ref{thrm:3.1Brown2001} and Lemma \ref{lemma:3.12McCallumHong}.
\begin{theorem}%[Improvement of Theorem \ref{thrm:3.1Brown2001}]
\label{thrm:3.1Brown2001-restricted}
    Let $n \geqslant 2$. Consider an open subset $U$ of $\R^{n-1}$, a real pseudo-polynomial $f\in C^\omega(U)[x_n]$ of positive degree, and a connected embedded analytic submanifold $S$ of $\R^{n-1}$ contained in $U$. Assume that the leading coefficient of $f$ is sign-invariant on $S$ and that $f$ never nullifies on $S$. If for every $\textbf{s} \in S$, there exists a restricted-order supporting submanifold for $\disc_{x_n}(f)$ and $S$ around $\textbf{s}$, then $f$ is degree-invariant on~$S$. 
\end{theorem}
\begin{proof}
    The proof follows the same lines as the previous one. We actually show that $f$ is locally degree-invariant on $S$ and conclude by connectedness.

    Let $\textbf{s} \in S$ and $R$ be a restricted-order supporting submanifold for $\disc_{x_n}(f)$ and $S$ around $\textbf{s}$. We choose again a parametrization $(V,\psi)$ of a connected open neighbourhood $N$ of $\textbf{s}$ in $R$ such that $N \cap S$ is a connected open neighbourhood of $\textbf{s}$ in $S$, and $\widehat{S} = \psi^{-1}(N \cap S)$ is a connected analytic submanifold of $V$. As above, we observe that the degree of $\psi^*_*f$ at $\textbf{v}\in\widehat{S}$ is equal to the degree of $f$ at $\psi(\textbf{v})\in N \cap S$. We thus show that $\psi^*_*f$ is degree invariant on $\widehat{S}$, and therefore, we check that the hypotheses of Theorem \ref{thrm:3.1Brown2001} (and Remark \ref{rem:adaptation-pseudopoly}) are fulfilled by this function.
    
  We denote by $q$  the (prior) degree of $\psi^*_*f \in C^\omega(V)[x_n]$ and by $p$ is the (prior) degree of $f\in C^\omega(U)[x_n]$ (with $q \leqslant p$). 
  Considering \eqref{eqn:3cases}, we deduce as above that $q=p$ or $q=p-1$, $\disc_{x_n}(\psi^*_*f)$ is not the zero function of $C^\omega(V)$ and is order invariant on $\widehat{S}$ (using Lemma \ref{lemma.A3McCallum1988} in the case $q = p-1$ only). 
  Since $p>0$, we have $q > 0$ unless $p=1$ and $q = p-1=0$.
  In this latter case ($q = 0$), we obtain directly that $\psi^*_*f$ is degree invariant on $\widehat{S}$: we observe that $\psi^*_*f(\textbf{v},x_n) = \psi^*a_0(\textbf{v})$ is independent of $x_n$ for every $\textbf{v} \in V$, and $\psi^*a_0$ never vanishes on $\widehat{S}$, otherwise $f$ would nullify at some point of $S$. This shows that when $q = 0$, $\psi^*_*f$ has constant degree $0$ on $\widehat{S}$.
  If $q >0$, $\psi^*_*f$ never nullifies on $\widehat{S}$ because if $\textbf{v}$ satisfies $E_\textbf{v}\psi^*_*f=0$ in $\R[x_n]$, then $E_{\psi(\textbf{v})}f=0$ in $\R[x_n]$, and $f$ nullifies at $\psi(\textbf{v})$, a contradiction. If $q=p$, the leading coefficient of $\psi^*_*f$ is $\psi^*a_p$ where $a_p$ is the leading coefficient of $f$, so it is sign invariant on $\widehat{S}$ by hypothesis. If $q=p-1$, then the leading coefficient of $\psi^*_*f$ is $\psi^*a_{p-1}$, and \eqref{eqn:3cases}, in combination with Lemma \ref{lemma.A3McCallum1988}, implies that is is order invariant, hence sign invariant on $\widehat{S}$.  Finally, $\psi^*_*f$ has a constant degree on $\widehat{S}$ by Theorem \ref{thrm:3.1Brown2001}.
\end{proof}

\begin{theorem}%[Improvement of Lemma \ref{lemma:3.12McCallumHong}]
\label{lemma:3.12McCallumHong-restricted}
    Let $n \geqslant 2$. Consider an open subset $U$ of $\R^{n-1}$, a real pseudo-polynomial $f\in C^\omega(U)[x_n]$ of positive degree and a connected embedded analytic submanifold $S$ of $\R^{n-1}$ contained in $U$. If for every $\textbf{s} \in S$, there exists a restricted-order supporting submanifold simultaneously for $\disc_{x_n}(f)$, the leading coefficient of $f$ and the trailing coefficient of $f$, and $S$ around $\textbf{s}$, then $f$ is nullification-invariant on~$S$.
\end{theorem}
\begin{remark}
We require the existence of the same restricted-order supporting submanifold for three functions. By Lemma \ref{lemma.A3McCallum1988}, this is equivalent to have a restricted-order supporting submanifold for their product.
\end{remark}

\begin{proof}
    We show that $f$ is locally nullification-invariant on $S$ and conclude by connectedness. 
    We denote by $a_p$ and $a_0$ the leading coefficient and trailing coefficient of $f$.
    Let $\textbf{s} \in S$ and $R$ be a restricted-order supporting submanifold simultaneously for $\disc_{x_n}(f)$, $a_p$ and $a_0$, and $S$ around $\textbf{s}$. We choose again a parametrization $(V,\psi)$ of a connected open neighbourhood $N$ of $\textbf{s}$ in $R$ such that $N \cap S$ is a connected open neighbourhood of $\textbf{s}$ in $S$, and $\widehat{S} = \psi^{-1}(N \cap S)$ is a connected analytic submanifold of $V$.
    
    Since $a_p|_R \neq 0$ in $C^\omega(R)$, $a_p|_N$ does not vanish identically (by analyticity and connectedness). The same holds for $a_0|_N$, and we know that the real pseudo-polynomial $\psi^*_*f \in C^\omega(V)[x_n]$ is of degree $p$ (the leading and trailing coefficients being $\psi^*a_p$ and $\psi^*a_0$), and that $\text{disc}_{x_n}(\psi^*_*f) = \psi^*\text{disc}_{x_n}(f)$. It is straightforward to verify that the assumptions Lemma \ref{lemma:3.12McCallumHong} are satisfied for $\psi^*_*f \in C^\omega(V)[x_n]$ on $\widehat{S}$, so we obtain the nullification-invariance of $\psi^*_*f$ on $\widehat{S}$. This shows that $f$ is nullification-invariant on $N \cap S$.
\end{proof}

As a corollary of the previous three theorems, we obtain a result that is analogous to the main Theorem 3.1 of \cite{McCallumHong2016}. We could obtain this result again using a similar proof technique as above, but we decided to obtain it as a corollary, as it is done in \cite{McCallumHong2016}.
\begin{corollary}
    \label{corollary:BetterMcCallum}
    Let $n \geqslant 2$. Consider an open subset $U$ of $\R^{n-1}$, a real pseudo-polynomial $f\in C^\omega(U)[x_n]$ of positive degree and a connected embedded analytic submanifold $S$ of $\R^{n-1}$ contained in $U$. Assume that $f$ does not always nullify on $S$. If for every $\textbf{s} \in S$, there exists a restricted-order supporting submanifold simultaneously for $\disc_{x_n}(f)$, the leading coefficient and the trailing coefficient, and $S$ around $\textbf{s}$, then $f$ is analytic delineable on $S$.
\end{corollary}
\begin{proof}
    Theorem \ref{lemma:3.12McCallumHong-restricted} together with the assumption on $f$ imply that $f$ never nullifies on $S$. Moreover, the hypothesis on the leading coefficient implies that it is locally sign-invariant on $S$, hence sign-invariant on $S$ by connectedness.
    Applying Theorem~\ref{thrm:3.1Brown2001-restricted}, we obtain that $f$ is degree-invariant on $S$. The conclusion follows from Theorem~\ref{thrm:McCallumPseudo-Restricted}.
\end{proof}
    
    \section{Compatibility}\label{sec:compatibility}
In this section, we will define the notion of \emph{compatibility} of a function with a CAD cell $C$. This will be flexible enough to guarantee that we can build in various situations a restricted-order supporting submanifold and therefore apply the results of Section \ref{sec:restricted-order}. 

The initial motivation of the  compatibility of a polynomial $f \in \R[\textbf{x}][x_n]$ with a CAD cell $C$ of $\R^n$ was based on the observation that projections polynomials often factor as a product of functions depending on fewer variables (i.e. of lower level), and that we may at some point in the projection process force them to be delineable over the relevant projection of the cell $C$ and sign-invariant on $C$. We wanted to be able to derive conclusions from the delineability of each of the factors, at their own level. We refined the initial motivation to obtain a recursive and general notion of compatibility. 

\subsection{Definitions}
We begin by introducing some additional notions needed to define compatibility.
The first one is a generalization of the notion of real root function that appears in Definition \ref{def:del}.
   
\begin{definition}\label{def:rootfunction}
    Let $S$ be an embedded analytic connected submanifold of $\R^{n-1}$ and $f \in C^\omega(S \times \R)$. We say that  $\theta \in C^\omega(S)$ is a root function of $f$ if there exists $\mu \in \N^*$ such that $\ord(E_{\textbf{x}}f, \theta(\textbf{x})) = \mu$ for every $\textbf{x} \in S$. We say that $\mu$ is the multiplicity of the root function $\theta$ of $f$.
\end{definition}
More generally, for such an $S \subseteq \R^{n-1}$, we say that $\theta \in C^\omega(S)$ is a root function of $f \in C^\omega(T)$ (with $T \subseteq \R^n$ embedded analytic submanifold containing $S \times \R$) over $S$ if $\theta$ is a root function of $f|_{S \times \R}$.

% We say that $\theta$ is a root function of $F$ over $S$ if $F$ is defined on $T=S\times \R$ and $\theta$ is a root function of $F$ with respect to the previous definition.\pierre[inline]{We discussed that we can probably simplify this definition by removing the $T$ and considering always $F$ defined on $S\times \R$.}
% \lucas[inline]{}
\begin{example}\label{ex:rootfunctions}
    Let $S = (-1,1)$ and define $f$ on $\R^2$ by $f(x_1,x_2) = (x_2-x_1^2)^2(x_2+\frac{1}{2})(2x_2-x_1+1)$. On the one hand, the map $\theta : S \to \R : x_1 \mapsto x_1^2$ is a root function of $f$ over $S$ with multiplicity $2$. On the other hand, the map $\eta : S \to \R : x_1 \mapsto -\frac{1}{2}$ is not a root function of $F$, even if $f(x_1,\eta(x_1)) = 0$ for every $x_1 \in S$. 
\end{example}

\begin{remark}\label{rem:rootfunctions-zero}
    The zero function admits no root function. Indeed, suppose for contradiction that, using the notation of Definition \ref{def:rootfunction}, $f = 0 \in C^\omega(S \times \R)$ admits $\theta$ as a root function of multiplicity $\mu \in \N^*$. Then, for every $\textbf{x} \in S$, we have $\mu = \ord(E_{\textbf{x}}f, \theta(\textbf{x})) = \ord(0, \theta(\textbf{x})) = +\infty$, a contradiction. 
\end{remark}

\begin{definition}
    Let $C \subseteq \R^n$ be a CAD cell. For every $\alpha \in [n]$, we say that the CAD cell
    $$T_\alpha(C) = \pi_{[\alpha-1]}(C) \times \R^{n-(\alpha-1)}$$
    is the $\alpha$-thickening of $C$. When the reference to $C$ is clear, we simply write $T_\alpha$ instead of $T_\alpha(C)$. Also, we identify $T_1$ with $\R^n$.
\end{definition}

We will make use of two distinct notions of level.
The first extends the usual notion of level for polynomials. Since our approach involves changes of variables that may take us beyond the polynomial setting, leading us to work with pseudo-polynomials and, more generally, analytic functions, it is useful to introduce a more general definition of the level of a function.
Roughly, a function has level at most $k$ if $f(\textbf{x})$ only depends on~$\textbf{x}_{[k]}$. 
\begin{definition}\label{level0}
A function $f$ defined on a set $S\subseteq \R^n$ has level at most $k \in [n]$, if for every $\textbf{x},\textbf{x}'\in S$ such that $\textbf{x}_{[k]}=\textbf{x}'_{[k]}$, we have $f(\textbf{x})=f(\textbf{x}')$.
It has level $k$ if it has level at most $k$ and not level at most $k-1$.
We say that $f$ has level $0$ if it is constant.
\end{definition}
A function defined on a set $S$ that has level at most $k$ actually corresponds to a function defined on $\pi_{[k]}(S)$, as the following result shows.
\begin{proposition}
Let $S$ be a subset of $\R^n$. A function $f$ defined on $S$ has level at most $k$ if and only if there exits a function $g$ defined on $\pi_{[k]}(S)$ such  $f(\textbf{x})=g(\textbf{x}_{[k]})$ for every $\textbf{x}\in S$. 
\end{proposition}
When $f$ has level $k$ we freely identify $f$ with its defining function $g$.
The second notion of level needed here is the nullification level, which identifies the first level at which the function under consideration nullifies at some point in the sense of Definition \ref{def:nullifies}.

\begin{definition}\label{def:nl}
    Let $C \subseteq \R^n$ be a CAD cell, $\alpha \in [n]$ and $f\in C^\omega(T_\alpha)$. For $\textbf{p} \in C$, the nullification level of $f$ at $\textbf{p}$ is
    \[\text{nl}(f,\{\textbf{p}\}) =  \min\left(\{\ell \in \{0, \ldots, n\} \; | \; \text{$f$ is nullified at $\textbf{p}_{[\ell]}$}\} \cup \{\infty\}\right).\]
    Finally, the nullification level $\text{nl}(f,C)$ of $f$ with respect to $C$ is given by $\text{nl}(f,C)=\min\left(\{\text{nl}(f,\{\textbf{p}\})\; |\;\textbf{p}\in C\}\right)$.
\end{definition}
In other words, $\text{nl}(f,C) = k \in [n]$ if and only if $f$ never nullifies on $\pi_{[k-1]}(C)$ and there exists $\textbf{x} \in \pi_{[k]}(C)$ such that $f$ nullifies at $\textbf{x} $. Moreover, $\text{nl}(f,C) = \infty$ if and only if $f$ never vanishes on $C$. 

Note that, as we continue, we will mainly consider functions defined on $T_\alpha$ whose nullification level is greater than or equal to $\alpha$.

\begin{definition}\label{def:compatibility}
Let  $C \subseteq \R^n$ be a CAD cell, $\alpha \in [n]$ and $f \in C^\omega(T_{\alpha})$. We say that $f$ is compatible with $C$ if either $\text{nl}(f,C) = \infty$, or  $\text{nl}(f,C) = \beta \geqslant \alpha$ and 
there exists $f_0,g_0 \in C^\omega(T_\beta)$ such that
\begin{enumerate}[(1)]
    \item\label{item:compat-point1} $f|_{T_{\beta}}= f_0g_0$ in $C^\omega(T_\beta)$;
    \item\label{item:compat-point2} $f_0$ has level $\beta$ and we have $\pi_{[\beta]}(C) = \pi_{[\beta-1]}(C) \odot \{\theta\}$, where $\theta$ is a root function of $f_0$ over $\pi_{[\beta-1]}(C)$;
    \item\label{item:compat-point3} $\text{nl}(g_0,C) > \beta$ and $g_0$ is compatible with $C$.
\end{enumerate}
\end{definition}

\begin{remark}
    Considering functions defined on $T_\alpha$ is necessary for the induction process. Moreover, if $f \in C^\omega(T_\alpha)$ is compatible and has nullification level $\beta\geqslant \alpha$, then $f|_{T_{\alpha'}}$ is compatible for every $\alpha'\in\{\alpha,\ldots,\beta\}$ if $\beta\neq \infty$, or any $\alpha'$ if $\beta=\infty$. 
\end{remark}
Observe that if $D \subseteq \R^{n-1}$ is a CAD cell on which $f \in C^\omega(D)[x_n]$ is delineable with real root functions $\theta_1< \cdots < \theta_K \in C^\omega(D)$, then $f$ is compatible with every sector and section given by such successive real root functions. Indeed, if $C$ is one of these sectors, then $f$ never vanishes of $C$ and thus $\nl(f,C) = \infty$. If $C$ is one of these sections $S\odot \{\theta_k\}$, then $\nl(f,C) = n$ since $f$ is delineable on $D$ and we have the decomposition $f|_{T_n} = f_0 \cdot g_0$ with $f_0 = f|_{T_n}$ and $g_0 = 1$ satisfying the previous definition. Moreover, a given $f$ can be compatible with a CAD $C$ of $\R^n$ without being delineable on $D = \pi_{[n-1]}(C)$ (see Example \ref{ex:rootfunctions}).

Note that for every CAD cell $C$ of $\R^n$, we have $T_1 = \R^n$, and that $\R[x_1, \ldots, x_n] \subseteq C^\omega(\R^n)$. The compatibility of an $n$-variate polynomial with a CAD cell is hence well defined.

\begin{example}
    We consider the CAD cell $C = \{0\} \odot (0,\infty) \odot \{\gamma_3\} \odot \{0\}$ of $\R^4$, with $\gamma_3(x_1,x_2) = \sqrt{x_2}$, and examine the compatibility of two functions, both analytic on $\R^4$.
    
    First we consider $f(\textbf{x}) = x_4$.  Since $\text{nl}(f,C) = 4$, we need to consider a factorization.  We
    will choose $f_0 = x_4$ and $g_0 = 1$, which clearly satisfies point \ref{item:compat-point1} of the definition.  For point \ref{item:compat-point2}, we note that $f_0$
    is delineable on $\pi_{[3]}(C)$ and has a single real root function given by the zero function. 
    Since $\text{nl}(g_0,C) = \infty$, point \ref{item:compat-point3} is satisfied.
    Thus, $f$ is compatible with $C$.

    Second, we consider $g(\textbf{x})= x_1 x_3 + x_4 x_3^2 - x_4 x_2$. The nullification level $\nl(g,C)$ is $3$, since $g$ never nullifies on $\pi_{[2]}(C)$ but always nullifies on $\pi_{[3]}(C)$. 
    We choose the factorization $f_0 = x_3^2-x_2$ and $g_0 = x_4$, which satisfies point \ref{item:compat-point1} because  
    $g|_{T_3}(\textbf{x})=(x_3^2-x_2)x_4$. Turning to point \ref{item:compat-point2}, $f_0$ has level $3$ and admits $\gamma_3$ as a root function over $\pi_{[2]}(C)$, as required.  Considering point \ref{item:compat-point3}, $g_0$ has nullification level 4, and is compatible with $C$ by the first part of this example.  Thus, $g$ is compatible with $C$.
\end{example}

\subsection{Basic properties}

In view of Section \ref{sec:applications}, we present some properties related with the previous definitions. The next lemma is useful to carry out some inductions. 

\begin{lemma}\label{lemma:nl-prod}
  Let  $C \subseteq \R^n$ be a CAD cell, $\alpha \in [n]$ and $f,g \in C^\omega(T_{\alpha})$. We have $$\text{nl}(f g,C)=\min(\text{nl}(f,C),\text{nl}(g,C)).$$ In particular, if $f$ does not vanish on $C$, then $\text{nl}(f g,C)=\text{nl}(g,C)$.
\end{lemma}
\begin{proof}
  If $\text{nl}(f,C)=\text{nl}(g,C)=\infty$, then $f$ and $g$ do not vanish on $C$ and $fg$ does not vanish on $C$ either, so $\text{nl}(fg,C)=\infty$. Otherwise if there exist $k\in\N$ %\lucas{Pq $\N^*$ et pas $\N$ ? Agreed and changed. However, I don't like these limit cases.}
  and $\textbf{x}\in\pi_{[k]}(C)$ such that $E_{\textbf{x}} f=0$ (as a function on $E_{\textbf{x}}T_\alpha$), then $E_{\textbf{x}} (fg) = E_{\textbf{x}}f \, E_{\textbf{x}}g=0$ also. This implies
  $\text{nl}(fg,C)\leqslant \text{nl}(f,C),$
and by symmetry  $\text{nl}(f g,C)\leqslant \min(\text{nl}(f,C),\text{nl}(g,C))$.

Conversely, if there exist $k \in \N$ %\lucas{$\in \N^*$ or $\in \N$,same as above} 
and $\textbf{x}\in\pi_{[k]}(C)$ such that $E_{\textbf{x}}(fg)=0$ in $C^\omega(E_{\textbf{x}}T_\alpha)$, then the product of the analytic functions $E_{\textbf{x}} f$ and $E_{\textbf{x}} g$ is zero in $C^\omega(E_{\textbf{x}}T_\alpha)$. Since $E_{\textbf{x}}T_\alpha$ is a CAD cell, the ring $C^\omega(E_{\textbf{x}}T_\alpha)$ is integral, and we have $E_{\textbf{x}} f=0$ or $E_{\textbf{x}} g=0$ in $C^\omega(E_{\textbf{x}}T_\alpha)$. %\lucas[inline]{If $E_\alpha f(x_{k+1:n}) \neq 0$, then $E_\alpha f$ does not vanish on a neighbourhood $U \subseteq \R^{n-k}$ of $x_{k+1:n}$. This implies that $E_\alpha g$ vanishes identically on $U$, hence on $\R^{n-k}$. I think this is how we prove that analytic functions on a suitable set form an integral ring.}
This implies that $\min(\text{nl}(f,C),\text{nl}(g,C))\leqslant \text{nl}(f g,C)$, as requested.
\end{proof}
\begin{proposition}[Compatibility and products]\label{prop:compatibility-product}
    Let  $C \subseteq \R^n$ be a CAD cell, $\alpha \in [n]$ and $f,g \in C^\omega(T_{\alpha})$.
If $f$ and $g$ are compatible with $C$, then $fg$ is compatible with $C$.
\end{proposition}
%\lucas[inline]{What about the converse ? We studied it in Liège (17/11/26).}
\begin{proof}
We proceed by induction on the nullification level of $fg$. 
For every $\beta \in \{1, \ldots, n, \infty\}$, we define the assertion $(A_\beta)$ by
\begin{itemize}
    \item[($A_\beta$)] For every $\alpha \in [n]$ such that $\alpha\leqslant\beta$ and $f,g \in C^\omega(T_{\alpha})$ such that $\nl(fg,C)=\beta$,  if $f$ and $g$ are both compatible with $C$, then $fg$ is compatible with $C$.
\end{itemize}
The base case $(A_\infty)$ is clearly true since in this case, $f,g$ and $fg$ are all compatible with $C$. 

We now assume that $(A_\infty), (A_n), \ldots, (A_{\beta+1})$ are true, and show that $(A_\beta)$ is true. 
We choose $\alpha \in [n]$ such that $\alpha\leqslant\beta$ and $f,g \in C^\omega(T_{\alpha})$ such that $\nl(fg,C)=\beta$.  We assume that $f$ and $g$ are compatible with $C$, and show that $fg$ is compatible with $C$. We have two cases to deal with.
    \begin{itemize}
        \item If $\text{nl}(f,C)\neq \text{nl}(g,C)$, we assume, without loss of generality, that $\text{nl}(f,C)=\beta$ and $\text{nl}(g,C)>\beta$. We can write  $f|_{T_\beta}=f_0g_0$ in $C^\omega(T_\beta)$ where $f_0, g_0 \in C^\omega(T_\beta)$ are as in Definition \ref{def:compatibility}. Then the decomposition $(fg)|_{T_\beta}=f_0(g_0g|_{T_\beta})$ holds in $C^\omega(T_\beta)$. This shows that $fg$ is compatible with $C$, because we can use the induction hypothesis with $g_0$ and $g|_{T_\beta}$, which are both compatible with $C$ and such that~$\nl(g_0g|_{T_\beta},C) > \beta$.

        \item If $\text{nl}(f,C)=\text{nl}(g,C)=\beta$, then we can write $f|_{T_\beta}=f_0g_0$ and $g|_{T_\beta}=f'_0g'_0$ in $C^\omega(T_{\beta})$, with the usual properties. We consider the decomposition $(fg)|_{T_\beta}=(f_0f'_0)(g_0g'_0)$ in $C^\omega(T_\beta)$. Moreover, by definition, $f_0$ and $f_0'$ have level $\beta$ and we have $\pi_{[\beta]}(C) = \pi_{[\beta-1]}(C) \odot \{\theta_\beta\}$, where $\theta_\beta$ is a root function of $f_0$ and $f'_0$ over $\pi_{[\beta-1]}(C)$. Therefore $f_0f'_0$ has level $\beta$ and $\theta_\beta$ is a root function of $f_0f_0'$ over $\pi_{[\beta-1]}(C)$. Finally, we use the induction hypothesis to show that $g_0g'_0$ is compatible with $C$, implying that $fg$ is compatible with $C$.\qedhere
    \end{itemize}
\end{proof}

The next result enables us to consider equality constraints. Indeed, if two functions agree on some suitable thickening of $C$, then they are simultaneously compatible with $C$.
\begin{proposition}\label{prop:1stbenefit}
     Let $C \subseteq \R^n$ be a CAD cell, $\alpha\in[n]$ and $f,g \in C^\omega(T_\alpha)$. If there exists  $\gamma$ such that $\alpha\leqslant\gamma\leqslant \text{nl}(fg,C)$ such that $f|_{T_\gamma} = g|_{T_\gamma}$ then $f$ is compatible with $C$ if and only if $g$ is.
\end{proposition}
\begin{proof}
    If  $\text{nl}(f,C) = \infty$, then $f$ never vanishes on $C$. Since $T_\gamma$ contains $C$, we have $\text{nl}(g,C)=\infty$ and the result follows. Otherwise, we first start by showing that $\text{nl}(g,C)=\text{nl}(f,C)$. Indeed, we have $\text{nl}(f,C) = \beta$ for some integer $\beta\geqslant \gamma$. Then there exists $\textbf{x}\in \pi_{[\beta]}(C)$ such that $E_{\textbf{x}}f=0$ as a function on $E_{\textbf{x}}T_\alpha = \R^{n-\beta}$. We now show that $E_{\textbf{x}}g=0$ in $C^\omega(\R^{n-\beta})$, which implies that $\nl(g,C) \leqslant \beta$. The equality of the nullification levels then follows by symmetry. We observe that if $\textbf{y}\in E_{\textbf{x}}T_\gamma = \R^{n-\beta}$, then we have
    \[E_{\textbf{x}}g(\textbf{y})=g(\textbf{x},\textbf{y})=f(\textbf{x},\textbf{y})=E_{\textbf{x}}f(\textbf{y})=0.\]
    We thus have $\nl(f,C)=\nl(g,C)=\beta\geqslant \gamma$. If $f$ is compatible with $C$,  there exist some functions $f_0,g_0 \in C^\omega(T_\beta)$ as in Definition \ref{def:compatibility} such that $f|_{T_\beta}=f_0g_0$ on $T_\beta$. Since $\beta \geqslant \gamma$, we have $T_\beta \subseteq T_\gamma$ and thus~$g|_{T_\beta}=f_0g_0$, which implies the compatibility of $g$ with $C$. The result follows by symmetry.
\end{proof}

The following example illustrates how the two preceding results can be applied, and how equality constraints can be exploited, for instance, through Gr\"obner bases reductions.
\begin{example}
    We show that if $f \in C^\omega(\R^4)$ is given by
    \begin{align*}
        f(x_1,x_2,x_3,x_4) =& -4 x_2^3 - 4 x_2^2 x_3 + x_1 x_3^3 - 2 x_2 x_3^3 - 4 x_2^3 x_4 - 4 x_2^2 x_3 x_4 +  x_2 x_4^2\\
        &+ x_3 x_4^2 + x_1^2 x_3^4 x_4^2 - 4 x_1 x_2 x_3^4 x_4^2 + 
 4 x_2^2 x_3^4 x_4^2 + x_2 x_4^3 + x_3 x_4^3,
    \end{align*}
    then $f$ is compatible with the CAD cell $C = (0,+\infty) \odot \{\gamma_2\} \odot \{\gamma_3\} \odot\{\gamma_4\}$, where $$\gamma_2(x_1) =\frac{x_1}{2}, \quad\gamma_3(x_1,x_2) = -x_2 \quad\text{ and } \quad \gamma_4(x_1,x_2,x_3) = -x_1.$$
    At first glance, it is not clear that $f$ is compatible with $C$, nor is there an obvious way to see why this should be the case. We therefore simplify $f$ on a suitable thickening by exploiting an equality constraint, as justified by Proposition~\ref{prop:1stbenefit}. The resulting expression will make compatibility with $C$ immediate from Proposition~\ref{prop:compatibility-product}.
 
    We observe that $\pi_{[2]}(C) = (0,+\infty) \odot \{\gamma_2\}$ is a section. Consequently, an equality constraint is satisfied throughout the corresponding thickening $T_3$. More precisely, if $\textbf{x} \in T_3$, then $\textbf{x}_{[2]} \in \pi_{[2]}(C)$ and hence $e(x_1,x_2)= 0$, where $e(x_1,x_2)= 2x_2 -  x_1$.
    Moreover, by rearranging the terms of $f$, or computing the normal form of $f$ with respect to the Gr\"obner basis $\{e\}$, we observe that
    $$f(x_1,x_2,x_3,x_4) = e^2(x_1,x_2) x_3^4 x_4^2 + e(x_1,x_2) x_3^3 + g(\textbf{x}),$$
    with $g(\textbf{x}) = (x_4-x_1) (x_4+x_1) (x_4+1)(x_3+x_2)$.
    Since $e$ vanishes on $T_3$, we have $f|_{T_3}=g|_{T_3}$. Moreover, we have $\nl(fg,C) = 3$. It follows from Proposition~\ref{prop:1stbenefit} that $f$ is compatible with $C$ if and only if $g$ is. The latter is immediate from Proposition~\ref{prop:compatibility-product}, since $g$ is a product of polynomials that are individually and obviously compatible with $C$.
\end{example}

\subsection{Construction of restricted-order supporting submanifolds}
In the nice case where nullification is not an issue, analytic delineability and restricted-order invariance coincide.  More precisely, if $f$ is analytic delineable over cell $C$, then it is $C\times\R$-restricted-order invariant in its sections over $C$.  Compatibility generalizes and reframes analytic delineability in order to handle nullification, and the following theorem in turn generalizes the connection with restricted-order invariance.  Essentially, it says that the compatibility of function $f$ with cell $C$ implies the restricted-order invariance of $f$ in $C$.  To make that precise, however, we need to answer the question: ``restricted'' to what?  It cannot be "$C$-restricted order", since $f|_C$ is the zero function.  The theorem gives the answer: there exists (locally) a restricted-order supporting manifold that works.
\begin{theorem}\label{thrm:compatible-supporting}
    Let $C \subseteq \R^n$ be a CAD cell, $\alpha\in[n]$ and $f \in C^\omega(T_\alpha)$. If $f$ is compatible with $C$, then for every $\textbf{s}$ in $C$, there exists a restricted-order supporting submanifold for $f$ and $C$ around $\textbf{s}$.
\end{theorem}
The proof of this key result, which allows us to connect the mild notion of compatibility with the results of Section~\ref{sec:restricted-order}, is divided into three parts (the three following subsections). The first two are preliminary and technical, while the third is devoted to the actual construction of the desired submanifold.

\subsubsection{Monge parametrizations of CAD cells}\label{subsub:Monge}

It is well known that CAD cells of $\R^n$ (see Definition \ref{def:CADcell}) are embedded analytic submanifolds of $\R^n$. We show here that they admit global Monge parametrizations (i.e. parametrizations by coordinates of $\R^n$), which will be useful in the next two parts of the proof.

By definition, if $C$ is an analytic CAD cell of $\R^n$, then it is built recursively from its projections $\pi_{[k]}(C)$, which are either sectors ($\pi_{[k-1]}(C)\odot (\alpha_k,\beta_k)$), or sections  ($\pi_{[k-1]}(C)\odot \{\gamma_k\}$).
The following lemma provides a general method for parametrizing a section or a sector from a parametrization of its base, initiating some induction procedure to parametrize CAD cells. Recall that $\text{id}$ the identity map of $\R$.

\clearpage
\begin{lemma}\label{lemma:Sodot}
If $(U,\varphi)$ is a local parametrization of an analytic $m$-dimensional submanifold $S$ of $\R^n$, then 
\begin{itemize}
\item$\left(U\odot(\alpha\circ\varphi,\beta\circ\varphi),  \varphi\times\id\right)$
is a local parametrization of $S\odot(\alpha,\beta)$ around every point of $\varphi(U)\odot(\alpha,\beta)$; 
\item $\left(U,\varphi\times(\gamma\circ\varphi)\right)$ is a local parametrization of $S\odot\{\gamma\}$ around every point of $\varphi(U) \odot \{\gamma\}$.
\end{itemize}
Moreover, if $(U,\varphi)$ is a global parametrization of $S$, then the parametrizations of $S\odot(\alpha,\beta)$ and $S\odot\{\gamma\}$ provided above are also global.
In particular, $S\odot(\alpha,\beta)$ and $S\odot\{\gamma\}$ are analytic submanifolds of $\R^{n+1}$ of respective dimensions $m+1$ and $m$. 
\end{lemma}
\begin{proof}
    It is straightforward to check that the sector $U\odot(\alpha\circ\varphi,\beta\circ\varphi)$ is open in $\R^{m+1}$, the map $\varphi \times \id$ is an immersion defined on this open subset and is a homeomorphism onto its image $\varphi(U) \odot (\alpha, \beta)$ (the inverse being $\varphi^{-1} \times \text{id}$). The proof for the section $S \odot \{\gamma\}$ is analogous.
\end{proof}

\begin{definition}\label{def:O}
If $C$ is a CAD cell, we denote by $\mathcal{O}_C$ (or by $\mathcal{O}$) the set of those indices $k$ such that $\pi_{[k]}(C)$ is a sector over $\pi_{[k-1]}(C)$. We usually denote these elements by $k_1<\cdots<k_m$, when $\mathcal{O}$ is not empty (i.e. when $C$ is not reduced to a singleton).
\end{definition}

\begin{proposition}\label{obs:obs1}
Let $C$ be an analytic CAD cell of $\R^{n}$, and denote $\mathcal{O}_C$ by $\{k_1,\ldots,k_m\}$. Then we have $C=\varphi(\Omega)$ where $\Omega$ is a full dimensional (open) CAD cell of $\R^m$ and $\varphi\colon\Omega\to\R^n$ is an analytic immersion and a homeomorphism onto $C$ (i.e. $(\Omega,\varphi)$ is a global parametrization of $C$) such that, for every $i \in \{1, \ldots, m\}$ and $\textbf{u} \in \Omega$, we have $\varphi_{k_i}(\textbf{u})=u_i$. Moreover, $\varphi$ can be chosen in such a way that $\varphi_{\ell}(\textbf{u})$ does not depend on $u_i$ if $k_i>\ell$.
\end{proposition}

\begin{proof}
We use the recursive definition of $C$, together with the definition of $\mathcal{O}$ and Lemma \ref{lemma:Sodot}, to define a sequence of open sets $\Omega_k$ ($k \in \{k_1, \ldots, n\}$) and the corresponding parametrization $\varphi_{[k]}$ of $\pi_{[k]}(C)$ defined on $\Omega_k$ in the following way. We start the induction with $k=k_1$. If $k_1=1$, then  $\pi_{[k_1]}(C)$ is an open interval $(\alpha_1,\beta_1)\subseteq\R$ and we can define $\Omega_1=(\alpha_1,\beta_1)$ and $\varphi_{k_1}(u_1)=u_1$ for every $u_1\in\Omega_{k_1}$.
If $k_1\neq 1$, then $\pi_{[k_1-1]}(C)=\{\textbf{c}_{[k_1-1]}\}$, for some $\textbf{c}_{[k_1-1]}\in\R^{k_1-1}$ (by definition of $k_1$) and we can set
\[\Omega_{k_1}=(\alpha_{k_1}(\textbf{c}_{[k_1-1]}), \beta_{k_1}(\textbf{c}_{[k_1-1]})) \text{ and }  \varphi_{[k_1]}(u_1)=(\textbf{c}_{[k_1-1]},u_1),\quad u_1\in\Omega_{k_1}.\]
It is easily seen that in both cases, the set $\Omega_{k_1}$ and the corresponding map $\varphi_{[k_1]}$ fulfil the desired properties. If the set $\Omega_k$ and the map $\varphi_{[k]}$ are built, then
\begin{enumerate}[$\bullet$]
 \item if $k+1\not\in\mathcal{O}$, i.e. $\pi_{[k+1]}(C)=\pi_{[k]}(C)\odot\{\gamma_{k+1}\}$, we set $\Omega_{k+1}=\Omega_{k}$ and $\varphi_{[k]}=\varphi_{[k-1]}\times (\gamma_{k+1}\circ\varphi_{[k-1]})$;
\item if $k+1=k_i\in\mathcal{O}$ (with $i>1$), that is $\pi_{[k+1]}(C)=\pi_{[k]}(C)\odot (\alpha_{k+1},\beta_{k+1})$, then we set $\Omega_{k+1}=\Omega_{k}\odot (\alpha_{k+1}\circ\varphi_{[k]},\beta_{k+1}\circ\varphi_{[k]})$ and $\varphi_{[k+1]}=\varphi_{[k]}\times\id$.
\end{enumerate}
Writing $\Omega=\Omega_n$ and $\varphi=\varphi_{[n]}$, it follows directly from the construction and by Lemma~\ref{lemma:Sodot} that $(\Omega,\varphi)$ has the desired properties.
\end{proof}
With the same notation as above, we will make use of a projection defined on $\R^n$ that selects the components corresponding to sectors in the definition of a cell $C$.
\begin{definition}
If $C$ is a CAD cell, we denote by $\pi$ the projection 
\[\pi:\R^n\to \R^m:(x_1,\ldots,x_m)\mapsto (x_{k_1},\ldots,x_{k_m}).\]
\end{definition}
One of the main features of the parametrization considered in Proposition \ref{obs:obs1} is the relation 
\[\pi \circ\varphi (\textbf{u})=\textbf{u},\quad\forall \textbf{u}\in\Omega.\]
Note that when $C$ is reduced to a singleton, it is parametrized by the open set $\Omega=\{0\}$ in $\R^0$, $\varphi$ is constant and $\pi$ maps $\R^n$ to $\R^0=\{0\}$.
Given a CAD cell $C \subseteq \mathbb{R}^n$, we henceforth consider the Monge parametrization $(\Omega, \varphi)$ and the projection $\pi$ introduced in this subsection. 
\subsubsection{$\ell$-adapted parametrizations}

 The following technical definition and lemmas take into account the constructions we will have to carry out in the proof of the main theorem of this section. 
 \begin{definition}\label{def:lparam}
    Let $C \subseteq \R^n$ be a CAD cell, $\alpha\in[n]$, $f \in C^\omega(T_\alpha)$ and $\textbf{s} \in C$.
    For $\ell \geqslant\alpha$, an $\ell$-adapted parametrization corresponding to $(f,C, \textbf{s})$ is a pair $(U \times I, \psi)$ where  
    \begin{enumerate}[(i)]
        \item\label{item:lparam-UIpsi} $U$ is connected and open in $\Omega$, $\varphi^{-1}(\textbf{s}) \in U$, $I$ is an open interval containing $0$ and $\psi : U \times I \to \R^n$ is analytic;
        \item\label{item:lparam-psiprop} We have $\psi(\textbf{u},0) = \varphi(\textbf{u})$, $\pi \circ \psi(\textbf{u},t) = \textbf{u}$ and $\psi_b(\textbf{u},t) = \varphi_b(\textbf{u}) + t$ on $U \times I$, for some and $b\geqslant \ell$;
        \item\label{item:lparam-proj}  $\pi_{[\ell-1]} \circ \psi (\textbf{u},t) = \pi_{[\ell-1]} \circ \varphi(\textbf{u})$ on $U \times I$; %Setting $R = \psi(U \times I)$, we have $\pi_{\ell-1}(R) \subseteq \pi_{\ell-1}(C)$.
        \item\label{item:lparam-order} The zero function $0 \in C^\omega(U)$ is a root function of $\psi^*f$ on $U$.%$\psi^*f$ 
    \end{enumerate}
\end{definition}
As shown below, Conditions \ref{item:lparam-UIpsi} and \ref{item:lparam-psiprop} imply that $R = \psi(U \times I)$ is a connected embedded real analytic submanifold of $\R^n$. Condition \ref{item:lparam-order} guarantees some desirable $R$-restricted order invariance of $f$. Finally, Condition \ref{item:lparam-proj} is a technical assumption useful to deal with thickenings in the proof of the main theorem and implies $\psi(U\times I)\subseteq T_\ell$.
\begin{lemma}\label{lemma:lparam}
    Let $C \subseteq \R^n$ be a CAD cell, $\textbf{s} \in C$ and $f \in C^\omega(\R^n)$. If $(U \times I, \psi)$ is an $\ell$-adapted parametrization corresponding to $(f,C, \textbf{s})$, then $R = \psi(U \times I)$ is a restricted-order supporting submanifold adapted to $f$ and $C$ around $\textbf{s}$.
\end{lemma}
\begin{proof}
     We show that $(U \times I, \psi)$ is a global parametrization of $R$. Firstly, $\psi$ is analytic by \ref{item:lparam-UIpsi}. To show that it is an immersion, we observe that by \ref{item:lparam-psiprop} we have 
     $\psi_{k_i}(\textbf{u},t)=\textbf{u}_{i}$ and therefore $\frac{\partial\psi_{k_i}}{\partial u_j} = \delta_{ij}$ for every $i,j\leqslant m$ and $\textbf{u}\in U$. Hence the submatrix $M'$ of the Jacobian matrix $M = \frac{\partial \psi}{\partial (\textbf{u}, t)}$ obtained by selecting the rows $k_1,\ldots,k_m$ and $b$ reads
\begin{align*}
    M' = \begin{pmatrix}
        \text{Id}_m & \textbf{0}_m\\
        \textbf{r}(\textbf{u},t) & 1
    \end{pmatrix}
\end{align*}
 on $U \times I$, for some row vector $\textbf{r}(\textbf{u},t)$ and is therefore nonsingular. We show that $\psi$ is an embedding onto its image since, again by \ref{item:lparam-psiprop}, its inverse is readily given by the restriction to $\psi(U \times I)$  of the map given by 
 \[\pi^{-1}(\Omega) \to \R^{m+1} : \textbf{x} \mapsto  (\pi(\textbf{x}), x_{b} - \varphi_{b}(\pi(\textbf{x}))).\]
 It is clear that $R$ is connected since $U \times I$ is.
 We now show that $R \cap C$ is a neighbourhood of $\textbf{s}$ in $C$. This follows from the equality $R \cap C = \varphi(U)$, since $\varphi$ is a homeomorphism from $\Omega$ to $C$. We prove this equality by double inclusion.
 We have $\varphi(U)\subseteq C$ since $(\Omega,\varphi)$ is a parametrization of $C$, but we also have $\varphi(U)=\psi(U\times\{0\})\subseteq R$ by Condition \ref{item:lparam-psiprop}. For the other inclusion, if $\textbf{p} \in R \cap C$, then there exist $(\textbf{u}, z) \in U \times I$ and $\textbf{u}' \in \Omega$ such that $\textbf{p} = \psi(\textbf{u},z) = \varphi(\textbf{u}')$. Applying $\pi$ side by side, we obtain $\textbf{u} = \textbf{u}'$. In particular, $\textbf{p} = \varphi(\textbf{u})\in \varphi(U)$. 
 
 Finally, we check the condition corresponding to $f$ and $R$. First, $f|_R \neq 0$ in $C^\omega(R)$ since $\psi^*f \neq 0$ in $C^\omega(U \times I)$. Indeed, $\psi^*f$ admits a root function (see Remark \ref{rem:rootfunctions-zero}). Second, by definition of the $R$-restricted order, we need to show that the order of $\psi^*f$ is constant on $\psi^{-1}(R \cap C)=U\times\{0\}$. This is the case by Lemma \ref{lemma:4.4MPP} since $0 \in C^\omega(U)$ is a root function of $\psi^*f$.
\end{proof}
\subsubsection{Proof of Theorem \ref{thrm:compatible-supporting}}

We consider a CAD cell $C$ of $\R^n$, $\alpha\in[n]$, $f \in C^\omega(T_\alpha)$ compatible with $C$, a point $\textbf{s} \in C$ and we construct a restricted-order supporting submanifold for $f$ and $C$ around $\textbf{s}$.
The first easy case to consider is when $\nl(f,C)=\infty$. We can choose the submanifold $R=C$. Then $R\cap C=C$ is a neighbourhood of $\textbf{s}$ in $C$, and $f$ never vanishes on $R=C$, so that its $R$-restricted order is constantly $0$ on $C$.

We now proceed by induction on $\ell = \nl(f,C) \in \N^*$.
By compatibility of $f$ with $C$, we have $\ell\geqslant\alpha$ and there exist some functions $f_0,g_0\in C^\omega(T_\ell)$, and a root function $\theta$ of $f_0$ over $\pi_{[\ell-1]}(C)$ as in Definition \ref{def:compatibility}.
We first consider a particular case that we will use as a starting point of the induction.

\clearpage
\begin{claim}\label{prop:J=1-nl} %[Claim 2 of V3]
    If $\nl(g_0,C) = \infty$, then there exists an $\ell$-adapted parametrization corresponding to $(f,C,\textbf{s})$.
\end{claim}
\begin{proof}[Proof of Claim \ref{prop:J=1-nl}]
    We start by recalling that $\pi_{[\ell]}(C) = \pi_{[\ell-1]}(C) \odot \{\theta\}$ is a section. We simply consider a deformation of $\varphi$ in the $\ell$-th direction given by
    \[\psi :\Omega\times \R\to\R^{n}:(\textbf{u},t)\mapsto \varphi(\textbf{u})+te_{\ell}.\]
   We now show that $(\Omega\times \R,\psi)$ is an $\ell$-adapted parametrization corresponding to $(f,C,\textbf{s})$. Items \ref{item:lparam-UIpsi}, \ref{item:lparam-psiprop}, and \ref{item:lparam-proj} follow directly from the definition of $\Omega$ and $\psi$, taking $b=\ell$.
     For \ref{item:lparam-order}, it remains to compute $\ord(E_{\textbf{u}}\psi^*f,0)$ for $\textbf{u} \in \Omega$. Since $\psi(\Omega \times \R) \subseteq T_\ell$, we have the factorization $\psi^{*}f=(\psi^*f_0)(\psi^*g_0)$ on $\Omega \times \R$. By Lemma \ref{lemma:ordmult=sommord}, and since the factor $\psi^*g_0$ does not vanish on $\Omega \times \{0\}$, we have $\ord(E_{\textbf{u}}\psi^*f,0) = \ord(E_{\textbf{u}}\psi^*f_0,0)$. We now compute the latter and show that it is the same for every $\textbf{u} \in \Omega$. The chain rule gives
    $$\partial^k_t \psi^*f_0(\textbf{u},t) =(\partial_{\ell}^kf_0)\left(\varphi(\textbf{u})+te_{\ell}\right)$$
    for every $k \in \N$. Hence, at $t=0$, since $f_0$ has level $\ell$ and writing $\textbf{x}_{[\ell-1]} = \pi_{[\ell-1]}(\varphi(\textbf{u}))$, this becomes
    \[\partial^k_t \psi^*f_0(\textbf{u},0) =(\partial_{\ell}^kf_0)(\pi_{[\ell]}(\varphi(\textbf{u})))=(\partial_{\ell}^kf_0)\left(\textbf{x}_{[\ell-1]},\theta\left(\textbf{x}_{[\ell-1]}\right)\right).\]
    Since $\theta$ is a root function of $f_0$ of some multiplicity $\mu \in \N^*$, the smallest index $k$ for which the right-hand side is nonzero does not depend on $\textbf{x}_{[\ell-1]}$, hence not on $\textbf{u}$, and is equal to $\mu$.
\end{proof}

We proceed by induction on $\ell$ from $n$ to $1$. If $\ell=n$, then by hypothesis  $\nl(g_0,C)=\infty$ and the existence of an $\ell$-adapted parametrization corresponding to $(f,C,\textbf{s})$ follows from Claim \ref{prop:J=1-nl}. We assume that such existence holds for every $f$ such that $\nl(f,C) > \ell$ and prove it for $\nl(f,C) = \ell$. If $\nl(g_0,C)=\infty$, then the result also follows from Claim \ref{prop:J=1-nl}. We now emphasize the last case to consider in the next claim.

\begin{claim}\label{prop:J>1-nl} % Claim 3 (V3)
If $\nl(g_0,C)=\ell'\in \N^*$ ($\ell'>\ell$), and if there exists an $\ell'$-adapted parametrization $(U' \times I', \psi')$ corresponding to $(g_0,C, \textbf{s})$, then there exists an $\ell$-adapted parametrization $(U \times I, \psi)$ corresponding to $(f,C,\textbf{s})$.
\end{claim}

\begin{proof}[Proof of Claim \ref{prop:J>1-nl}]
 The idea to construct $\psi$ is to deform $\psi'$ along the $\ell$-th direction by means of a suitable function $h$, so that, the restrictions of $g_0$ and $f_0$ to $\psi(U \times I)$ are tightly related (see Equation \eqref{eq:h} below). With the aim of obtaining that relation, we construct $h$, then $\psi$, as follows. 
    
    Recall that $\pi_{[\ell]}(C) = \pi_{[\ell-1]}(C) \odot \{\theta\}$ and $\theta$ is a root function of $f_0$ with multiplicity $\mu$. For $\lambda \in \R$, we consider the analytic map $ F \colon U' \times I' \times \R \to \R$ defined by
    \begin{equation}\label{eqn:F}
      F(\textbf{u},t,z) = \left(\partial_\ell^{\mu-1}f_0\right)\left(\psi'(\textbf{u},t)+ze_\ell\right) - \lambda g_0\left(\psi'(\textbf{u},t)+ze_\ell\right).
    \end{equation} 
    We compute
    \[ F(\varphi^{-1}(\textbf{s}),0,0)=\left(\partial_\ell^{\mu-1}f_0\right)\left(\psi'(\varphi^{-1}(\textbf{s}),0)\right)-\lambda g_0\left(\psi'(\varphi^{-1}(\textbf{s}),0)\right)=\partial_\ell^{\mu-1}f_0(\textbf{s})-\lambda g_0(\textbf{s})=0,\]
    and
    \[\partial_zF(\textbf{u},t,z)=\left(\partial_\ell^{\mu}f_0\right)\left(\psi'(\textbf{u},t)+ze_\ell\right) - \lambda \left(\partial_\ell g_0\right)\left(\psi'(\textbf{u},t)+ze_\ell\right).\]
    For $\lambda=0$ we have $(\partial_zF)(\varphi^{-1}(\textbf{s}),0,0)= \partial_\ell^{\mu}f_0(\textbf{s})\neq 0$, so we can choose $\lambda\neq 0$ sufficiently small such that $(\partial_zF)(\varphi^{-1}(\textbf{s}),0,0)$ stays non-zero. Moreover, since $\partial_zF $ and $\partial_\ell^{\mu}f_0$ are both analytic we can ensure that $(\partial_zF) (\textbf{u},t,z)$ and $\partial_\ell^{\mu}f_0\left(\psi'(\textbf{u},t)+ze_\ell\right)$ are not zero for every $(\textbf{u},t,z)$ in a neighbourhood $N$ of $(\varphi^{-1}(\textbf{s}),0,0)$.

    By the real analytic Implicit Function Theorem (Theorem 2.3.5 of \cite{KrantzParks}), there exist a connected open neighbourhood $U\times I$ of $(\varphi^{-1}(\textbf{s}), 0)$ in $U'\times I'$, an open interval $J$ containing $0$, such that $U\times I\times J\subseteq N$ and an analytic function $h\colon U\times I\to J$ such that
             \begin{equation}\label{eqn:TFI}
        \left((\textbf{u},t,z) \in U\times I\times J \text{ and }
        F(\textbf{u},t,z) = 0 \right)  \iff  \left(
        (\textbf{u},t) \in U\times I \text{ and }
        z = h(\textbf{u},t)\right).
    \end{equation}
   We define the analytic map
    \begin{equation}\label{eq:psi-nl}\psi : U \times I \to \R^n : (\textbf{u}, t) \mapsto \psi'(\textbf{u},t) + h(\textbf{u}, t) \textbf{e}_{\ell}.
    \end{equation}
Before continuing, we shall need two additional observations on $h$ and $\psi$.
First, for every $ \textbf{u}\in U$, we have
\[h(\textbf{u},0) = 0.\]
Indeed, by \eqref{eqn:TFI}, this assertion is readily equivalent to $F(\textbf{u},0,0) = 0$, which is always satisfied by definition of $F$, the assumptions on $f_0, g_0$ and Item \ref{item:lparam-psiprop} for $(U' \times I',\psi')$.
Second, since $\psi$ has values in $T_\ell$ and $F(\textbf{u},t,h(\textbf{u},t))=0$ for every $(\textbf{u},t)\in U\times I$ (by definition of $h$), we have
\begin{equation}\label{eq:h}
\psi^*\partial_\ell^{\mu-1}f_0=\lambda \psi^*g_0\quad \mathrm{in}\quad C^\omega(U\times I).
\end{equation}
We now check that $(U\times I, \psi)$ is an $\ell$-adapted parametrization corresponding to $(f,C,\textbf{s})$.
Condition \ref{item:lparam-UIpsi} is readily satisfied by construction.
For Condition \ref{item:lparam-psiprop}, we note that for every $\textbf{u} \in U$, since $h(\textbf{u},0)=0$, we have $\psi(\textbf{u},0) = \psi'(\textbf{u},0) = \varphi(\textbf{u)}$. Moreover, we have $\pi\circ\psi=\pi\circ \psi'$ by construction since $\ell \notin \mathcal{O}_C$, but also $\psi_b=\psi'_b$ since $b\geqslant \ell'>\ell$ (where $b$ is given by Condition \ref{item:lparam-psiprop} for $\psi'$).

Condition \ref{item:lparam-proj} holds because, by construction and by assumption on $\psi'$ (recall that $\ell<\ell'$), we have $$\pi_{[\ell-1]}\circ \psi(\textbf{u},t)=\pi_{[\ell-1]}\circ\psi'(\textbf{u},t) = \pi_{[\ell-1]}\circ\varphi(\textbf{u}).$$
We now analyse Condition \ref{item:lparam-order}. Since $\psi(U \times I) \subseteq T_\ell$, we have $\psi^{*}f=(\psi^*f_0)(\psi^*g_0)$ on $U \times I$. Thus, for every $\textbf{u}\in U$, we have
\[\ord(E_\textbf{u}\psi^*f,0)=\ord(E_\textbf{u}\psi^*f_0,0)+\ord(E_\textbf{u}\psi^*g_0,0).\]
To complete the proof, we will show that
\begin{align}
    \ord(E_\textbf{u}\psi^*g_0,0) &= \ord(E_\textbf{u}\psi'^*g_0,0),\label{eqn:ordpsig0}\\
    \ord(E_\textbf{u}\psi^*f_0,0) &= \mu \ord(E_\textbf{u}\psi^*g_0,0).\label{eqn:ordpsif0}
\end{align}
The conclusion will then follow by Condition \ref{item:lparam-order} for $\psi'$. 

We first show that for every $k \in \N$ and $(\textbf{u},t) \in U \times I$, we have
    \begin{equation}\label{eqn:dtkf0}
        \partial_t \psi^* \partial_{\ell}^kf_0(\textbf{u},t) = \psi^*\left(\partial_{\ell}^{k+1}f_0\right)(\textbf{u},t)\; \partial_th(\textbf{u},t).
    \end{equation}
Indeed, taking into account that $\partial_\ell^k f_0$ has level $\ell$, and $\pi_{{[\ell]}}(\psi(\textbf{u},t)) =\pi_{{[\ell]}}(\varphi(\textbf{u}) + h(\textbf{u},t)e_\ell)$ we write
 \[\psi^*\partial_\ell^k f_0(\textbf{u},t) = \partial_\ell^k f_0(\psi'(\textbf{u},t) + h(\textbf{u},t)e_\ell)=\partial_\ell^k f_0(\varphi(\textbf{u}) + h(\textbf{u},t)e_\ell)\]
 and so
\begin{align*}
\partial_t \psi^*\partial_\ell^k f_0(\textbf{u},t) &= \left(\partial_{\ell}^{k+1}f_0\right)(\varphi(\textbf{u}) + h(\textbf{u},t)e_\ell) \; \partial_th(\textbf{u},t)\nonumber
    \\&= \left(\partial_{\ell}^{k+1}f_0\right)(\psi'(\textbf{u},t) + h(\textbf{u},t)e_\ell) \; \partial_th(\textbf{u},t)
    = (\partial_\ell^{k+1} f_0)(\psi(\textbf{u},t))\; \partial_th(\textbf{u},t).
\end{align*} 

To prove \eqref{eqn:ordpsig0}, we establish some relations between the derivatives with respect to $t$ of $\psi^*g_0$ and $\psi'^*g_0$ (see Equation \eqref{eqn:psithetag0} below).  We first show the equality 
\begin{equation}\label{eqn:key}
A(\textbf{u},t)\partial_t\psi^*g_0(\textbf{u},t)=\partial_tF(\textbf{u},t,z)|_{z=h(\textbf{u},t)},
\end{equation}
on $U\times I$, where the function $A$ defined by
\begin{equation}
    A(\textbf{u},t)=-\lambda\frac{\partial_zF(\textbf{u},t,z)|_{z=h(\textbf{u},t)}}{(\partial_\ell^\mu f_0)(\psi(\textbf{u},t)).}
\end{equation}
is well-defined, analytic and never vanishes on $U \times I$. This follows from \eqref{eqn:deriTFI} and \eqref{eq:orderh} that we now derive. Differentiating the identity $F(\textbf{u},t,h(\textbf{u},t))=0$ with respect to $t$, we obtain on the one hand 
\begin{equation}\label{eqn:deriTFI}
    -\partial_zF(\textbf{u},t,z)|_{z=h(\textbf{u},t)} \partial_th(\textbf{u},t) = \partial_tF(\textbf{u},t,z)|_{z=h(\textbf{u},t)}.
\end{equation}
% \lucas[inline]{The previous equality is the usual way to obtain the derivative of $h$ w.r.t derivatives of $F$: $\partial_th(\textbf{u},t) = -\frac{\partial_tF(\textbf{u},t,h(\textbf{u},t))}{\partial_zF(\textbf{u},t,h(\textbf{u},t))}$}
On the other hand, considering \eqref{eqn:dtkf0} with $k = \mu-1$ and differentiating \eqref{eq:h}, we thus obtain
 \begin{equation}\label{eq:orderh}\partial_th(\textbf{u},t)=\lambda \frac{\partial_t(\psi^*g_0)(\textbf{u},t)}{(\partial_\ell^\mu f_0)(\psi(\textbf{u},t))},\end{equation}
 and \eqref{eqn:key} follows. Using this equation as a starting point, an easy induction enables us to show that for $k\geqslant 1$, there exist $H_1^{(k)},\ldots,H_{k-1}^{(k)} \in C^\omega(U \times I)$ such that
\begin{equation}\label{eq:orderK}A(\textbf{u},t)\partial_t^k\psi^*g_0(\textbf{u},t)=[\partial_t^kF(\textbf{u},t,z)]|_{z=h(\textbf{u},t)}+\sum_{s=1}^{k-1}H_s^{(k)}(\textbf{u},t)(\partial_t^{s}\psi^*g_0)(\textbf{u},t).\end{equation}
Evaluating \eqref{eq:orderK} at $t=0$ and using $h(\textbf{u},0) = 0$, we obtain
\begin{equation}\label{eqn:psithetag0}
    A(\textbf{u},0)(\partial_t^k\psi^*g_0)(\textbf{u},0)=-\lambda(\partial_t^k\psi'^*g_0)(\textbf{u},0)+\sum_{s=1}^{k-1}H_s^{(k)}(\textbf{u},0)(\partial_t^{s}\psi^*g_0)(\textbf{u},0).
\end{equation}
This relation implies \eqref{eqn:ordpsig0}. Assume indeed that $\ord(E_\textbf{u}\psi^*g_0,0)= a\in\N^*$, i.e. $\partial_t^rE_{\textbf{u}}\psi^*g_0(0) = \partial_t^r\psi^*g_0(\textbf{u},0)  = 0$ for every $r \in \{0, \ldots, a-1\}$, and $\partial_t^aE_{\textbf{u}}\psi^*g_0(0) = \partial_t^a\psi^*g_0(\textbf{u},0) \neq 0$. Then for $k\in\{0,\ldots,a-1\}$, Equation \eqref{eqn:psithetag0} reduces to $(\partial_t^k\psi'^*g_0)(\textbf{u},0)=0$, while for $k=a$ it reads
\[A(\textbf{u},0)(\partial_t^a\psi^*g_0)(\textbf{u},0)=-\lambda(\partial_t^a\psi'^*g_0)(\textbf{u},0).\]
Since $A(\textbf{u},0)\neq 0$, we obtain $\partial_t^a\psi'^*g_0(\textbf{u},0)\neq 0$ and therefore $\ord(E_\textbf{u}\psi'^*g_0,0)=a$, as requested.

We now prove Equation \eqref{eqn:ordpsif0}. For $k \in \{0, \ldots, \mu-1\}$, since $\psi^* \partial_{\ell}^kf_0(\textbf{u},0) = 0$ and $h(\textbf{u},0) = 0$, Equations \eqref{eqn:dtkf0} and \eqref{eq:orderh} imply
    \begin{equation}\label{eqn:orderpsif0}
        \ord(E_{\textbf{u}}\psi^*\partial_{\ell}^kf_0,0) =\ord(E_{\textbf{u}}\psi^*\partial_{\ell}^{k+1}f_0,0) + \ord(E_{\textbf{u}}\psi^*g_0,0)
    \end{equation}
Therefore the sequence $n_k=\ord(E_{\textbf{u}}\psi^*\partial_{\ell}^kf_0,0)$ for $k \in \{0, \ldots, \mu\}$ is arithmetic and the result follows from $n_\mu=0$.
\end{proof}
    \section{Some applications, a new paradigm and its benefits}\label{sec:applications}
    In the two preceding sections, we established several technical results. In Section \ref{sec:restricted-order}, we extended McCallum's results by introducing the notion of a supporting submanifold. We then showed in Section \ref{sec:compatibility} that compatibility is sufficient to construct such submanifolds. 
    We are now ready to bring these results together and apply them to CAD construction.  A complete description of a CAD construction algorithm, and one that leverages the advantage of the new approach will have to wait for a subsequent paper.  So here we just outline what the basic approach could be.  Note that one important motivation for our reformulation of projection in terms of restricted order and compatibility is to allow for optimizations and improvements that leverage specific properties of certain classes of inputs.  We give one example optimization that the new projection theory allows below.
    
    \begin{corollary}\label{cor:final}
        Let $f \in \R[\textbf{x};x_n]$ be of positive degree (in $x_n$) and  $C \subseteq \R^{n-1}$ be a CAD cell. We respectively denote by $l, t$ and $D$ its leading coefficient, trailing coefficient and  discriminant (with respect to $x_n$). 
        \begin{enumerate}
            \item If $l, t$ and $D$ are compatible with $C$, then $f$ is nullification-invariant on $C$.
            \item If $f$ never nullifies on $C$, $l$ is sign-invariant on $C$ and if $D$ is compatible with $C$, then $f$ is degree-invariant on $C$.
            \item If $f$ is degree-invariant on $C$ and does not always nullify on $C$, and if $D$ is compatible with $C$, then $f$ is analytic delineable on $C$.
        \end{enumerate}
        In particular, if $f$ does not always nullify on $C$, and if $l, t$ and $D$ are compatible with $C$, then $f$ is analytic delineable on $C$.
    \end{corollary}
    \begin{proof}
        It is a direct consequence of Theorem \ref{thrm:compatible-supporting} with Theorems \ref{lemma:3.12McCallumHong-restricted}, \ref{thrm:3.1Brown2001-restricted}, \ref{thrm:McCallumPseudo-Restricted} and Corollary \ref{corollary:BetterMcCallum}.
    \end{proof}
    \vspace{0.2cm}
    With Corollary~\ref{cor:final} in hand, we can consider the basic projection operation.  The projection of squarefree polynomial $f$ with positive degree in $x_n$ in the most general case is $l$, $t$ and $D$, and we will require a CAD cell that is compatible with each of them in order to lift into $x_n$ space and decompose into cells that are compatible with $f$.  If we can determine that $f$ is never nullified, we only need $l$ and $D$ in the projection, and $l$ will only need to be sign invariant, which is weaker than compatibility.
    How to handle the situation in which projection factors are nullified at single-point cells is described below.  
    Handling nullification over positive-dimensional cells will be addressed in future work.  Leveraging equational constraints is another subject for future work. Other input-specific optimizations will be considered in future work as well, except for the example given below.  For all of these developments, the hope is that the stronger 
    structural properties of CAD based on restricted-order invariance and compatibility will allow for stronger results than have been possible with McCallum's original order-invariance-based approach. 

    \subsection{An example applying the new theory to optimize aspects of projection}
    Here we give one example of applying the new theory to optimize CAD projection for certain kinds of inputs. The intent is to demonstrate how the new approach allows for stronger results.

    A valuable benefit of the new theory of CAD projection based on restricted-order invariance and compatibility is Proposition \ref{prop:1stbenefit}.  We give one example of its importance here.  Suppose polynomial $f$ is quadratic in $x_n$, say $$f(\textbf{x},x_n)=a(\textbf{x})x_n^2+b(\textbf{x})x_n+c(\textbf{x}),$$ and $C \subseteq \R^{n-1}$ is a cell in which the leading coefficient of $f$ (in $x_n$) never vanishes, but in which the discriminant of $f$ always vanishes.  Then $f$ is delineable over $C$ --- even if the discriminant is not compatible with $C$.  This is easily seen by defining $$g(\textbf{x},x_n) = a(\textbf{x}) \left(x_n + \frac{b(\textbf{x})}{2a(\textbf{x})}\right)^2$$ and noting that $f|_{C \times \R} = g|_{C\times \R}$.
    This means that $f$ is compatible with a cell over $C$ if and only $g$ is compatible with the cell and, of course,
    $g$ is delineable over $C$, with $\theta(\textbf{x}) = -\frac{b(\textbf{x})}{2 a(\textbf{x})}$ being its one and only root function.
    
    \begin{example}
    Consider $f(\textbf{x},x_4) = x_4^2 + 2 x_2 x_4 + x_1 x_3^2 - x_2 x_3 + x_1 x_3$
    and the CAD cell $C = \{0\}\odot\{0\}\odot\R$.  The discriminant $\text{disc}_{x_4}(f)(\textbf{x}) =-4 \left( x_1 x_3^2 - x_2 x_3 + x_1 x_3 - x_2^2\right)$ is nullified on $\pi_{[2]}(C)$ and is not compatible with $C$.  However, by the previous argument, $f$ is delineable over $C$ so we do not need to refine $C$ into sub-cells compatible with $\text{disc}_{x_4}(f)$. 
    \end{example}

    It is important to note that this optimization is not possible with McCallum's projection or Lazard's projection, because neither has an analogue of Proposition \ref{prop:1stbenefit}.  In both cases, we would be forced to refine cell $C$ to ensure the order-invariance of $f$ (respectively, the Lazard-valuation invariance) so that we could continue to lift into higher dimensions.

    \subsection{Nullification, and a complete projection for the well-oriented case}
    It remains to analyse what happens when $f$ always nullifies on $C$.  In future work, we hope to describe a projection based on restricted order and compatibility that is \emph{complete}, i.e., that is able to handle nullification of projection factors over positive dimensional cells.  For the present paper, we show how to handle 
    nullification on single-point cells.  This allows us to handle what McCallum called \emph{well-oriented} sets
    of input polynomials, which characterizes the inputs for which McCallum's projection is valid.

    We now present a result in the specific case when $C = \{\textbf{s}\}$ is a singleton in $\R^{n-1}$.  It enables us to continue the lifting procedure in the compatible paradigm when the nullification is isolated.
    
    Recall that the greatest common divisor is well-defined up to multiplication by a unit in any unique factorization domain (UFD). Moreover, if $\mathcal{R}$ is a UFD, then so is the polynomial ring $\mathcal{R}[y]$. Given a polynomial $f = \sum_{k=0}^p a_k y^k \in \mathcal{R}[y]$, we define its content $\cont_\mathcal{R}(f) \in \mathcal{R}$ and its primitive part $\prim_\mathcal{R}(f) \in \mathcal{R}[y]$ (with respect to $\mathcal{R}$) by
    $\text{cont}_\mathcal{R}(f) = \gcd (a_0, \ldots, a_p)$ and $f(y) = \text{cont}_\mathcal{R}(f) \text{prim}_\mathcal{R}(f)(y)$. 
    
    \begin{proposition}\label{prop:isolatednullification}
        Let $f \in \R[\textbf{x};x_n]$ and $\textbf{s} \in \R^{n-1}$ be such that $\nl(f,\{\textbf{s}\}\times \R) = n-1$. Setting $\textbf{s}'
=\textbf{s}_{[n-2]}$, for every CAD cell $A \subseteq \{\textbf{s}\} \times \R$, $\prim_{\R[x_{n-1}]}\left(E_{\textbf{s}'}f\right)$ is compatible with $A$ if and only if $f$ is compatible with~$A$. Moreover, $\prim_{\R[x_{n-1}]}\left(E_{\textbf{s}'}f\right)$ does not nullify on $C=\{\textbf{s}\}$.
    \end{proposition}
\begin{proof}
     We write $g = E_{\textbf{s}'}f, c = \cont_{\R[x_{n-1}]}(g), p = \prim_{\R[x_{n-1}]}(g)$. Since $\R[x_{n-1}]$ and $\R[x_{n-1},x_n]$ are embedded in $C^\omega(\R^n)$, we freely identify $g$, $c$, and $p$ with their respective images in $C^\omega(\R^n)$.
First, we use Proposition \ref{prop:1stbenefit} to show that $f$ is compatible with $A$ if and only if $g$ is. Indeed, by assumption, we have $
        \nl(f,A) = n-1 = \nl(g,A)$. Moreover, we have $T_{n-1} = \{\textbf{s}'\} \times \R^2$ so that $f|_{T_{n-1}} = g|_{T_{n-1}}$, and the conclusion follows.

We thus have to show that $g=cp$ is compatible with $A$ if and only if $p$ is. It is readily verified that $c$ is compatible with $A$. Indeed, since $c$ is a greatest common divisor, we have $c \neq 0$ in $\R[x_{n-1}]$, and hence also in $C^\omega(\R^n)$. Moreover, since $c(s_{n-1}) = 0$, there exist $\mu \in \N^*$ and $M \in \R[x_{n-1}]$ such that $M(s_{n-1}) \neq 0$ and 
        \begin{equation}\label{eqn:cmu}
            c(x_{n-1}) = (x_{n-1} - s_{n-1})^\mu M(x_{n-1}).    
        \end{equation}
         Each factor is compatible with $A$, and the compatibility of $c$ with $A$ follows from Proposition \ref{prop:compatibility-product}. It then follows from Proposition~\ref{prop:compatibility-product} that the compatibility of $p$ with $A$ implies the compatibility of $g$ with~$A$.
         
For the converse, assume that $g$ is compatible with $A$. Since $\nl(g,A) = n-1$, there exists $f_0, g_0 \in C^\omega(T_{n-1})$ with the usual properties. Using \eqref{eqn:cmu}, we thus have on $T_{n-1}$
     \[
        g(\textbf{x}) = (x_{n-1} - s_{n-1})^\mu M(x_{n-1})p(\textbf{x}) = f_0(\textbf{x})g_0(\textbf{x})
        \]
        where $f_0$ has level $n-1$ (only depends on $x_{n-1}$), admits $s_{n-1}$ as a root function with multiplicity $\nu$, and $g_0$ is compatible and has nullification level greater than $n-1$. We claim that $\mu=\nu$. Indeed,
        \begin{itemize}
            \item If $\mu>\nu$, we compute $\partial_{n-1}^\nu g(\textbf{s},x_n)$. Due to the first expression of $g$, it is zero. Due to the second one, it is $(\partial_{n-1}^\nu f_0)(\textbf{s},x_n)g_0(\textbf{s},x_n)$. Since $\partial_{n-1}^\nu f_0(\textbf{s},x_n)$ is a non-zero constant, we obtain $g_0(\textbf{s},x_n)=0$ for every $x_n$, so that $E_\textbf{s}g_0=0$ and the nullification level of $g_0$ is strictly less than $n$, a contradiction.
             \item If $\mu<\nu$, we compute $\partial_{n-1}^\mu g(\textbf{s},x_n)$. Proceeding as above, we obtain
             $\mu!M(s_{n-1})p(\textbf{s},x_n)=0$, a contradiction with the fact that $p$ is a primitive part.
        \end{itemize}
        So we have $\mu=\nu$ and the same computations yield
        \[\partial_{n-1}^\mu g(\textbf{s},x_n) = \mu!M(s_{n-1})p(\textbf{s},x_n)=(\partial_{n-1}^\mu f_0)(\textbf{s},x_n)g_0(\textbf{s},x_n),\]
        and so 
        \[p(\textbf{s},x_n)=\left(\frac{(\partial_{n-1}^\nu f_0)(\textbf{s},x_n)}{\mu!M(s_{n-1})}\right)g_0(\textbf{s},x_n),\]
        where the first factor is a nonzero constant.
\end{proof}
\begin{remark}
    In the previous proposition, it follows from the proof that we can replace $\prim_{\R[x_{n-1}]}(E_{s'}f)$ with $\partial_{n-1}^\mu f(\textbf{s}, x_n)$, which is the first derivative of $f$ that does not nullify at $\textbf{s}$.
\end{remark}

\begin{example}
    We consider $f(x_1,x_2,x_3) =(x_2^2+x_2)x_3^3+(x_1+x_2)x_3^2+ x_2^2x_3-x_1^2 \in \R[x_1,x_2,x_3]$, $\textbf{s} = (0,0)$ and $s' = 0$. Clearly, $\nl(f,\{\textbf{s}\} \times \R) = 2$ and $g = E_{s'}f(x_2,x_3) = (x_2^2+x_2)x_3^3+x_2x_3^2+ x_2^2x_3^2  $. We easily compute $\prim_{\R[x_2]}(g) = (x_2+1)x_3^3+x_3^2$, and so $f$ is compatible with the five cells defined over $\{\textbf{s}\}$ by the sections $\{\textbf{s}\} \odot \{-1\}$ and $\{\textbf{s}\} \odot \{0\}$. Note that $\partial_{2}f(\textbf{s},x_3) = x_3^2(x_3+1)$.
\end{example}
\section{Conclusion}
The present work provides the foundation for a new theory of projection. The main features consist in considering the order of functions restricted to suitable submanifolds instead of their global order, and introducing the new theoretical tool to use restricted order properly: the notion of restricted order supporting submanifold  (see Section \ref{sec:restricted-order}). Furthermore, we generalize the concept of delineability by introducing the new notion of compatibility in Section \ref{sec:compatibility}. Theorem \ref{thrm:compatible-supporting} ties the two concepts together and we finally illustrate in Section \ref{sec:applications} some of the advantages of this new approach. We already have a number of results that build on this foundation and we are working on more, which we intend to be the subject of future writings.
\section*{Acknowledgements}
    The authors thank Naïm Zénaïdi for fruitful discussions in the early stages of this project, which inspired some of the developments presented here. 

\section*{AI disclosure}
    AI was only used for grammar and phrasing corrections during the writing process.

%\nocite{*}
%\addcontentsline{toc}{chapter}{Bibliography}
\normalem
\bibliography{references.bib}

\end{document}